\PassOptionsToPackage{unicode}{hyperref}
\PassOptionsToPackage{hyphens}{url}
\PassOptionsToPackage{dvipsnames,svgnames,x11names}{xcolor}
\documentclass[
  english,
  10pt,
  5p,times,twocolumn,number]{elsarticle}
\usepackage{xcolor}
\usepackage{amsmath,amssymb}
\usepackage{iftex}
\ifPDFTeX
  \usepackage[T1]{fontenc}
  \usepackage[utf8]{inputenc}
  \usepackage{textcomp} 
\else 
  \usepackage{unicode-math} 
  \defaultfontfeatures{Scale=MatchLowercase}
  \defaultfontfeatures[\rmfamily]{Ligatures=TeX,Scale=1}
\fi
\usepackage{lmodern}
\ifPDFTeX\else
\fi
\IfFileExists{upquote.sty}{\usepackage{upquote}}{}
\IfFileExists{microtype.sty}{
  \usepackage[]{microtype}
  \UseMicrotypeSet[protrusion]{basicmath} 
}{}
\makeatletter
\@ifundefined{KOMAClassName}{
  \IfFileExists{parskip.sty}{%
    \usepackage{parskip}
  }{
    \setlength{\parindent}{0pt}
    \setlength{\parskip}{6pt plus 2pt minus 1pt}}
}{
  \KOMAoptions{parskip=half}}
\makeatother
\ifLuaTeX
\usepackage[bidi=basic,shorthands=off]{babel}
\else
\usepackage[bidi=default,shorthands=off]{babel}
\fi
\ifLuaTeX
  \usepackage{selnolig} 
\fi
\providecommand{\tightlist}{%
  \setlength{\itemsep}{0pt}\setlength{\parskip}{0pt}}
\journal{Nuclear Materials and Energy}
\myfooter[L]{Preprint}
\biboptions{sort&compress}
\usepackage{microtype}
\usepackage{caption}
\usepackage{balance}
\usepackage{placeins}
\usepackage{booktabs}

\setkeys{Gin}{width=0.94\linewidth}

\makeatletter
\def\fps@figure{!htbp}
\makeatother

\let\bnoldbibliography\bibliography
\renewcommand{\bibliography}[1]{\FloatBarrier\balance\bnoldbibliography{#1}}
\usepackage{bookmark}
\IfFileExists{xurl.sty}{\usepackage{xurl}}{} 
\hypersetup{
  pdflang={en},
  colorlinks=true,
  linkcolor={blue},
  filecolor={Maroon},
  citecolor={Blue},
  urlcolor={blue},
  pdfcreator={LaTeX via pandoc}}

\begin{document}

\begin{frontmatter}

\title{Plasma-driven hydrogen permeation through pulsed-laser-deposited B-N-O films on nickel}

\author[ku]{Arseniy A. Kuzmin\corref{cor1}}
\ead{arseniy.a.kuzmin@gmail.com}
\author[ku]{Shusuke Dochi}
\author[ku]{Haruto Yamamoto}
\author[ku]{Rei Kawabata}
\author[ku]{Jinya Hayashi}
\author[ku]{Taiichi Shikama}
\author[qst]{Tomoko Kawate}
\author[riam]{Takumi Onchi}
\author[ku]{Masahiro Hasuo}
\author[riam]{Kazuaki Hanada}
\author[nifs,sokendai]{Suguru Masuzaki}

\cortext[cor1]{Corresponding author.}

\address[ku]{Graduate School of Engineering, Kyoto University, Kyoto, Japan}
\address[qst]{National Institutes for Quantum Science and Technology, 801-1 Mukoyama, Naka, Ibaraki 311-0193, Japan}
\address[riam]{Research Institute for Applied Mechanics, Kyushu University, Kasuga 816-8580, Japan}
\address[nifs]{National Institute for Fusion Science, 322-6 Oroshi-cho, Toki, Gifu 509-5292, Japan}
\address[sokendai]{The Graduate Institute for Advanced Studies, SOKENDAI, 322-6 Oroshi-cho, Toki, Gifu 509-5292, Japan}

\begin{abstract}

Boronization and boron or boron nitride powder injection leave
boron-containing layers on plasma-facing surfaces, and hydrogen
transport through them bears on recycling, retention and tritium
permeation. We measured hydrogen permeation through
\(50\ \mu\mathrm{m}\) Ni membranes at \(500\ \mathrm{^\circ C}\), bare
and coated with a micrometre-thick, boron-rich B-N-O film deposited by
pulsed laser deposition from a hexagonal BN target; the films consist of
plate-like grains with 15--23 at.\% oxygen and crystalline h-BN domains.
The upstream face was exposed to hydrogen at
\(2.0\times10^{-2}\ \mathrm{Torr}\) (2.7 Pa), first alone and then with
a hot-cathode discharge. Through bare Ni the plasma-driven flux, the
increase above the gas-driven level, reached
\((2.0\)--\(2.3)\times10^{18}\ \mathrm{H\ m^{-2}\ s^{-1}}\). At 390 s
after ignition an intact film lowered this flux 56--75-fold and a
damaged film 28--43-fold, and at their maxima the films lowered it
13--22-fold, while the gas-driven flux was not reduced. Through the
intact film the plasma-driven flux built up over the 27-min discharge;
through the damaged film part of it arrived within a minute. On bare Ni
the gas-driven flux, set by dissociative uptake, is 1/100--1/180 of the
diffusion-limited flux, and the plasma, which bypasses this step, raises
the dissolved hydrogen concentration about tenfold. The film does not
hinder the uptake of molecular hydrogen but impedes or returns
plasma-supplied hydrogen, as overlapping grains would, with gas passing
between them and plasma particles landing on them. The slow build-up
points to hydrogen storage or transport in the film. On a plasma-facing
wall such a layer would lower and delay plasma-driven hydrogen uptake by
the metal.

\end{abstract}


\end{frontmatter}

\section{1. Introduction}\label{introduction}

Boron-based wall conditioning is a long-standing strategy for reducing
oxygen and other impurities in magnetic-fusion devices
\citep{Winter1996, Buzhinskij1997, Nakano2003}. Interest in
boron-containing walls has recently renewed with boron and boron nitride
powder injection in present devices
\citep{Bortolon2019, Effenberg2021, Lunsford2022} and with boronization
planned as part of wall conditioning for the all-tungsten ITER first
wall \citep{Pitts2025, Houben2025}. Boron-containing layers are not only
chemical getters. They can also affect hydrogen isotope retention,
recycling, and permeation, which are central questions for tritium
inventory control: frequent boronization is estimated to dominate fuel
retention in an all-tungsten ITER \citep{Pitts2025}.

Hydrogen from molecular gas and hydrogen supplied by a plasma enter a
metal through different steps. In gas-driven permeation (GDP), molecular
hydrogen adsorbs, dissociates, dissolves, diffuses, and recombines. In
plasma-driven permeation (PDP), atoms and ions bypass the dissociation
step, ions are implanted below the surface, and the plasma creates
defects in the near-surface region. A surface layer therefore need not
change the two by the same factor. In simultaneous ion- and gas-driven
permeation experiments on nickel the ion-driven component was set by
implantation and surface recombination rather than by the equilibrium
uptake that controls GDP
\citep{Yamaguchi1987, Nagasaki1988, CauseyBaskes1987}, and surface
chemistry can drive atom- and ion-driven fluxes to superpermeation
\citep{Livshits1990}.

That distinction has been important in earlier permeation-probe and
plasma-driven permeation studies in the spherical tokamak QUEST and
related devices, including Ni membranes \citep{Takagi2011}, F82H steel
probes, ferritic alloy membranes, PdCu atomic-hydrogen probes, and
tungsten-coated F82H membranes
\citep{Zhou2014PFR, Zhou2015JNM, Onaka2016NME, Kuzmin2016Vacuum, Xu2017PFR},
and in steady-state atomic-hydrogen flux mapping with permeation-probe
arrays \citep{Kuzmin2021NME}.

Boron nitride is not only a convenient laboratory analogue for such
layers. BN powder is one of the media used for the powder-injection
conditioning above: in the Large Helical Device (LHD), boron and boron
nitride powder injections improved wall conditions in real time,
reducing recycling and depositing boron-containing layers on
plasma-facing surfaces \citep{Lunsford2022}. How such B-N-derived
deposits transport hydrogen under plasma exposure is therefore an
operational question. For controlled film preparation, BN is also
practical: it can be deposited from a stable BN target, and its
chemistry is less air-sensitive than elemental boron or boron-hydrogen
films. Hexagonal BN and BN nanosheets are widely studied as chemically
and thermally stable barrier layers \citep{Liu2013}, while atomically
thin h-BN has also been shown to conduct thermal protons under
electrochemical conditions \citep{Hu2014}. Under gas-driven conditions,
BN coatings on stainless steel have been shown to reduce hydrogen and
deuterium permeation, with transients sensitive to the BN structure and
its trapping \citep{Itakura1996, Checchetto1997, Tamura2014}, and
nitride coatings are established candidates in the
hydrogen-permeation-barrier literature \citep{Nemanic2019}. Under
plasma-driven loading, the closest precedent we are aware of is a
comparison of plasma- and gas-driven deuterium permeation through
TiB\textsubscript{2}-coated Kovar membranes, where the coating
suppressed the gas-driven flux an order of magnitude more strongly than
the plasma-driven one, because ions implant directly into the coating
while molecular uptake is confined to coating defects \citep{Kerst1985};
we have not found plasma-driven permeation measurements through
BN-coated membranes.

Those studies do not determine how a micrometre-thick boron-containing
film on a metal membrane changes hydrogen permeation during plasma
exposure. The present work measures plasma-driven and gas-driven
permeation through Ni membranes, bare and coated with a boron-rich B-N-O
film deposited by pulsed laser deposition (PLD) from a hexagonal BN
target. Films of this series contain crystalline h-BN domains,
identified by the Raman \(\mathrm{E_{2g}}\) line, and 15--23 at.\%
oxygen (Section 3.2). Like the layers that boronization and powder
injection leave on plasma-facing surfaces, the film is boron-rich and
contains oxygen; unlike boronization layers, which are amorphous and
30--320 nm thick \citep{An2026}, the present film is about
\(1.7\ \mu\mathrm{m}\) of plate-like grains, and the gas-driven result
depends on these grains (Section 4.1). Ni was chosen as the substrate
for three reasons. Hydrogen permeation through Ni is well studied
\citep{Nagasaki1988, Takagi2011, Lee2013}, so the effect of the film can
be told from that of the metal. On a single-element membrane anything
deposited from the plasma is easy to detect. And the diffusion lag of
hydrogen through a \(50\ \mu\mathrm{m}\) Ni membrane at
\(500\ \mathrm{^\circ C}\) is less than a second, so that the surfaces
and the film set the response. Bare Ni membranes measured in the same
plasma source give the reference. The question is whether such a film
changes plasma-driven permeation differently from gas-driven permeation.

\section{2. Methods}\label{methods}

\subsection{2.1 PLD setup and B-N-O film
preparation}\label{pld-setup-and-b-n-o-film-preparation}

\begin{figure*}[!tb]
\centering
\includegraphics[width=\textwidth]{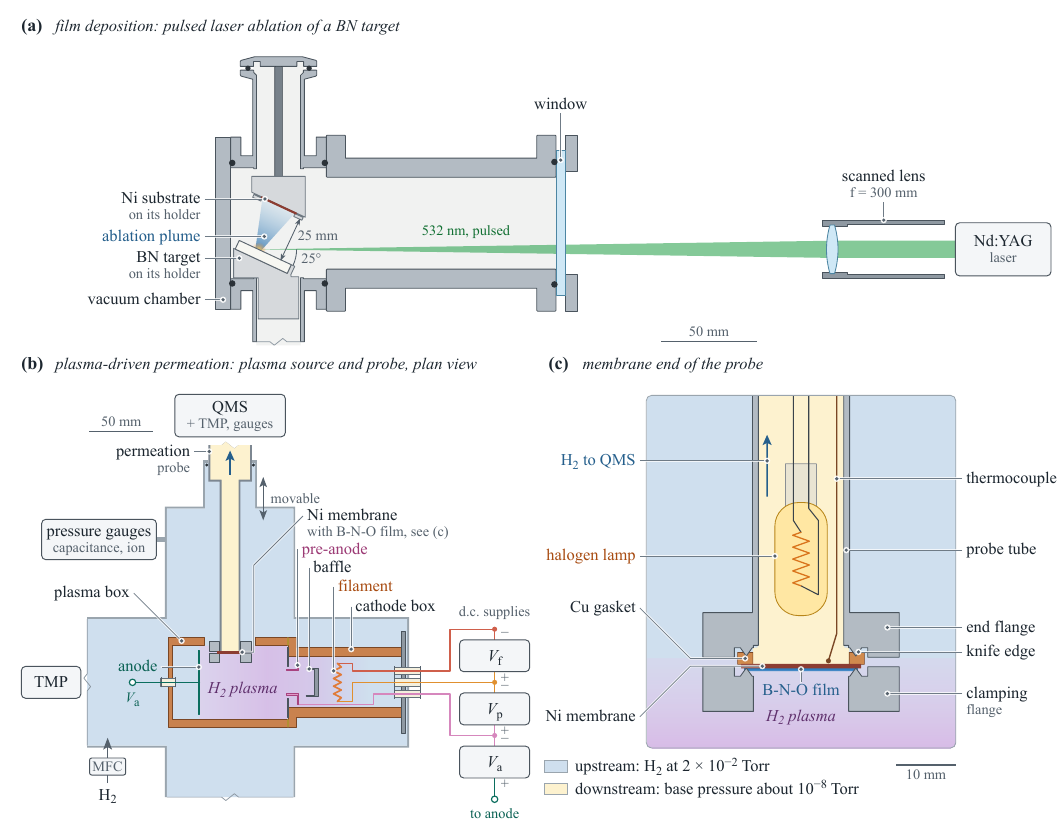}
\caption{Film deposition and permeation apparatus. (a) Pulsed laser deposition, vertical section through the laser axis. The 532 nm beam is focused through a window onto the BN target and scanned over it by moving the lens; target and Ni substrate are parallel, inclined at $25^\circ$ to the beam and 25 mm apart. (b) Plasma source and permeation probe, plan view. Electrons from the heated tungsten filament in the cathode box sustain a discharge to the pre-anode; the anode in the plasma box, at higher potential, draws the plasma to the membrane at the end of the probe. $V_\mathrm{f}$, $V_\mathrm{p}$, and $V_\mathrm{a}$ are the filament-heating, pre-anode, and anode supplies; open circles mark the two ends of the anode lead. Hydrogen enters the plasma vessel through a mass-flow controller (MFC). The vessel and the probe each have a turbomolecular pump (TMP) and pressure gauges, and the probe, movable along its axis, carries the quadrupole mass spectrometer (QMS). (c) Membrane end of the probe. The Ni membrane rests with its bare face on a Cu gasket between two CF flanges, whose knife edges press through the film along the seal line; the film faces the plasma. A halogen lamp behind the membrane and a thermocouple in contact with it set its temperature.}
\label{fig:apparatus}
\end{figure*}

The films were deposited by PLD, an established route to
micrometre-thick boron-based coatings at room temperature
\citep{Dellasega2017}, in a test chamber. A crystalline hexagonal BN
target (\(30\ \mathrm{mm}\times30\ \mathrm{mm}\times5\ \mathrm{mm}\),
nominal purity \(>99\) \%) was ablated with a frequency-doubled Nd:YAG
laser (Quantel Q-smart 450) at \(532\ \mathrm{nm}\), a
\(10\ \mathrm{Hz}\) repetition rate, and \(200\ \mathrm{mJ}\) pulse
energy. The target and substrate were mounted at approximately
\(25^\circ\) to the laser beam axis, with a \(25\ \mathrm{mm}\)
target-substrate distance (Fig.~\ref{fig:apparatus}(a)). The chamber was
pumped by a rotary pump alone and held at
\(0.15\)--\(0.20\ \mathrm{Torr}\) (20--27 Pa; 1 Torr = 133.3 Pa); the
background gas during deposition was the residual gas of the unbaked
chamber, mostly water and air components from outgassing. The beam was
focused by a single achromatic lens of \(300\ \mathrm{mm}\) focal length
on a motorized mount, which scanned the spot across the target for
\(30\ \mathrm{min}\) per run, corresponding to \(1.8\times10^{4}\)
pulses. The substrates were cleaned in ethanol in an ultrasonic bath
before mounting.

A Cu witness foil was coated first (Section 3.1), and then, in the same
configuration, the Ni membranes for the permeation experiments, a new
membrane for each run. The membranes were discs \(20\ \mathrm{mm}\) in
diameter cut from \(50\ \mu\mathrm{m}\) Ni foil (Nilaco, 99+ \%; 99.94
\% Ni and \(0.049\)--\(0.051\ \mathrm{mm}\) by the mill certificate).
The film on them was \(19\ \mathrm{mm}\) in diameter and covered the
whole plasma-exposed area of the mounted membrane (Section 2.3).

\subsection{2.2 Film characterization}\label{film-characterization}

The films were characterized ex situ by scanning electron microscopy
(SEM) with energy-dispersive X-ray spectroscopy (EDS) and by Raman
spectroscopy, the latter being a standard probe for boron-based and
plasma-facing material surfaces \citep{Pardanaud2023}. EDS was done with
an Oxford Instruments Ultim Max detector on a Hitachi SU-8020 SEM, which
also gave the SEM images. EDS gives the elemental composition, for light
elements semi-quantitatively. Raman spectra were taken in air with the
group's home-built spectrometer (\(532\ \mathrm{nm}\) excitation,
\(500\ \mathrm{mW}\) at the laser, echelle spectrometer; supplement,
Fig.~S1) to compare the deposited film with the BN target.

\subsection{2.3 Permeation experiment}\label{permeation-experiment}

Permeation was measured with the Ni membrane mounted between an upstream
plasma vessel and a downstream permeation probe connected to a
quadrupole mass spectrometer (QMS; ULVAC Qulee BGM-102)
(Fig.~\ref{fig:apparatus}(b)). The plasma vessel and the probe are each
evacuated by their own turbomolecular and rotary pumps; the base
pressure was below \(10^{-6}\ \mathrm{Torr}\) (\(10^{-4}\) Pa) upstream
and about \(10^{-8}\ \mathrm{Torr}\) (\(10^{-6}\) Pa) downstream. The
membrane disc was clamped between two CF flanges with their standard
knife edges, resting on a Cu gasket with its uncoated face toward the
downstream side, so that the coated face was exposed to the plasma
(Fig.~\ref{fig:apparatus}(c)). The knife edge presses through the film
along the seal line, outside the plasma-exposed area. The membrane is
electrically grounded through the probe. Before each run helium was
admitted to the plasma vessel: the QMS showed no helium leak through the
membrane or its seal. The membrane was baked at
\(500\ \mathrm{^\circ C}\) for 6--8 h before each run, with the probe
walls heated by a belt heater. During the runs the halogen lamp held the
membrane at \(500\ \mathrm{^\circ C}\) under feedback control from the
thermocouple in contact with it, within \(0.5\ \mathrm{^\circ C}\)
during every discharge.

Hydrogen was admitted to the plasma vessel through a mass-flow
controller to \(2.0\times10^{-2}\ \mathrm{Torr}\) (2.7 Pa), measured
with a capacitance manometer, which needs no gas-species correction. The
plasma was generated by a hot-cathode discharge
(Fig.~\ref{fig:apparatus}(b)). The cathode is a tungsten filament,
\(0.5\ \mathrm{mm}\) in diameter and \(150\ \mathrm{mm}\) long, heated
with about \(20\ \mathrm{A}\). The pre-anode at the exit of the cathode
box, about \(100\ \mathrm{V}\) above the cathode, sustains the
discharge, and the anode, a \(50\ \mathrm{mm}\) stainless-steel disc
about \(50\ \mathrm{V}\) above the pre-anode, draws the plasma into the
plasma box toward the membrane. The plasma current \(I_\mathrm{p}\)
reported below is the total discharge current.

The ion flux to the membrane, taken as the Bohm flux of hydrogen ions,
is \((5\)--\(9)\times10^{20}\ \mathrm{H\ m^{-2}\ s^{-1}}\), the range
spanning H\textsuperscript{+} to H\textsubscript{3}\textsuperscript{+}
ions (supplement, Table S1). It follows from Langmuir-probe sweeps in
the same source, with the probe beside the membrane, in hydrogen at
\((2.1\)--\(2.2)\times10^{-2}\ \mathrm{Torr}\) and a plasma current of
\(2.1\ \mathrm{A}\): an electron temperature of about \(9\ \mathrm{eV}\)
and an electron density of about \(3\times10^{16}\ \mathrm{m^{-3}}\).
Over the 1620-s discharge through the intact film the ion fluence is
\((0.9\)--\(1.5)\times10^{24}\ \mathrm{H\ m^{-2}}\). The ions reach the
grounded membrane with tens of eV: at this electron temperature the
sheath in front of a floating surface alone is
\(3.3\)--\(3.9\,T_\mathrm{e}\), that is \(30\)--\(35\ \mathrm{V}\), for
H\textsuperscript{+} to H\textsubscript{3}\textsuperscript{+}.

Three membranes were measured. A bare Ni membrane was exposed to two
discharges with hydrogen kept on throughout: a first of
\(724\ \mathrm{s}\) and, 6 min after its end, a reference discharge of
\(388\ \mathrm{s}\). A coated membrane with an intact film was exposed
to one discharge of \(1620\ \mathrm{s}\). The film of a second coated
membrane was scratched near its edge during mounting, which exposed a
few short lines and spots of bare Ni (supplement, Fig. S3). This
membrane was exposed to a discharge in two phases (supplement, Fig.~S4)
and shows what open areas in the film do.

\subsection{2.4 Flux conversion and separation of gas- and plasma-driven
fluxes}\label{flux-conversion-and-separation-of-gas--and-plasma-driven-fluxes}

Hydrogen leaves the downstream Ni surface by recombination, as
H\textsubscript{2}, and the QMS followed it at \(m/z=2\), sampled every
0.4--0.8 s. The QMS current was converted to a hydrogen flux with a
calibration of the probe against a measured hydrogen flow, following
earlier permeation-probe studies \citep{Zhou2015JNM, Kuzmin2016Vacuum};
the sensitivity of the QMS was calibrated after each run and differed by
at most 6 \% between the runs (supplement, Section S8). The flux is
referred to the plasma-exposed area of the membrane inside the clamping
flange, of radius \(8.0\ \mathrm{mm}\), and is given in hydrogen atoms
per square metre and second, \(\mathrm{H\ m^{-2}\ s^{-1}}\), one
H\textsubscript{2} molecule counting as two atoms.

The \(m/z=2\) background of the probe and the QMS, present without
hydrogen upstream, was subtracted to give the permeation flux \(J\); its
level before gas admission is the zero of
Figs.~\ref{fig:bare-ni-pdp-current}, \ref{fig:bn-pdp-current} and
\ref{fig:gdp-before-after}. Time is counted from ignition, when
\(I_\mathrm{p}\) rises above \(0.2\ \mathrm{A}\). Before ignition, with
hydrogen alone upstream, \(J\) is the gas-driven flux
\(J_\mathrm{GDP}\). The plasma-driven flux is the increase above it
during the discharge, \(J_\mathrm{PDP}(t)=J(t)-J_\mathrm{GDP}\). The
background drifted over a run, and the gas-driven level can be read over
a shorter or a longer time before ignition; the ranges quoted in Section
3 cover these choices (supplement, Section S3, Fig. S2 and Table S2).
Table S2 also gives the plasma-driven maximum with the gas-driven level
taken after the discharge, the case discussed in Section 3.4.

\section{3. Results}\label{results}

\subsection{3.1 PLD produced micrometre-thick B-N-O
films}\label{pld-produced-micrometre-thick-b-n-o-films}

A 30-min deposition at \(0.15\)--\(0.20\ \mathrm{Torr}\) increased the
mass of the Cu witness foil from \(73.40\pm0.05\ \mathrm{mg}\) to
\(75.67\pm0.05\ \mathrm{mg}\), a gain of \(2.27\pm0.07\ \mathrm{mg}\);
the film was uniform and did not peel. For two of the Ni foils coated
afterwards in the same configuration the mass gain is known: a
\(16\ \mathrm{mm}\) film gained \(1.03\pm0.07\ \mathrm{mg}\) and a
\(19\ \mathrm{mm}\) film \(1.11\pm0.50\ \mathrm{mg}\). At the density of
crystalline h-BN the \(19\ \mathrm{mm}\) film is
\(1.7\pm0.8\ \mu\mathrm{m}\) thick on average; a lower effective density
of the plate-like deposit would make it proportionally thicker. EDS
detects the Ni substrate only weakly through films of this series
(Section 3.2), which agrees with a thickness comparable to the EDS
interaction depth of about \(2\ \mu\mathrm{m}\).

\subsection{3.2 SEM-EDS and Raman: a boron-rich B-N-O film with
crystalline h-BN
domains}\label{sem-eds-and-raman-a-boron-rich-b-n-o-film-with-crystalline-h-bn-domains}

\begin{figure}[!htbp]
\centering
\includegraphics[width=0.94\linewidth]{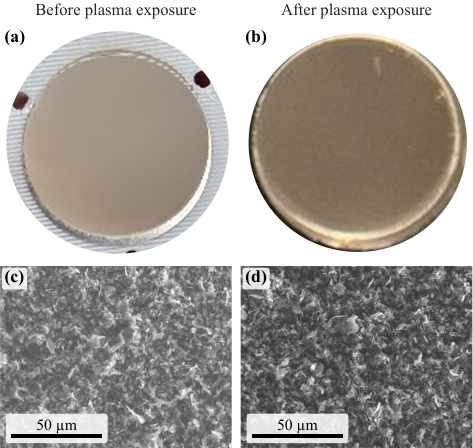}
\caption{The film shows the same plate-like grains before and after the plasma exposure. (a,b) Photographs of the coated membrane before and after the exposure, under different lighting. (c,d) SEM images of the film surface before and after the exposure, at the same magnification; plate-like grains cover the surface in both. Scale bars $50\ \mu\mathrm{m}$.}
\label{fig:sample-sem}
\end{figure}

Before exposure, EDS of the film surface of a coated Ni membrane gave B
54, N 22 and O 23 at.\%, with traces of F and Al
(Table~\ref{tab:eds-composition}): the film contains more boron than
nitrogen (B:N about 2.5) and 23 at.\% oxygen, a boron-rich B-N-O film
rather than stoichiometric BN. As-deposited films on three other Ni
foils of the series gave B 52--53, N 26--29 and O 17--20 at.\%. The film
on the Cu witness foil gave B 56, N 29 and O 15 at.\% (supplement, Table
S3). PLD boron films take up oxygen from the background gas in
proportion to its pressure; the uptake is 10--13 \% even at
\(5\times10^{-4}\ \mathrm{Pa}\) \citep{Dellasega2017}. Deposition at
\(0.15\)--\(0.20\ \mathrm{Torr}\) accounts for the oxygen content here.
Plate-like grains cover the surface (Fig.~\ref{fig:sample-sem}(c)): the
film is a layer of overlapping grains rather than a continuous sheet.

After the exposure the same membrane gave less oxygen (\(18.2\) against
\(29.0\ \mathrm{mass\%}\)), no fluorine, and traces of Cr, Fe and Ni
(Table~\ref{tab:eds-composition}). Cr and Fe may be stainless steel
sputtered from the probe end around the membrane and deposited on the
film during the discharges; the lower oxygen content points to reduction
of the surface by hydrogen. Ni at the level seen after exposure is also
found in as-deposited films of the same series on Ni foils (supplement,
Table S3): it is the substrate seen through the film (Section 3.1).

\begin{table}[!htbp]
\centering
\caption{EDS composition of the film surface of a coated Ni membrane before and after the plasma exposure ($\sigma \le 0.2$ mass\% for every element); light elements are semi-quantitative. A blank entry means the element was not reported.}
\label{tab:eds-composition}
\footnotesize
\begin{tabular}{lrrrr}
\toprule
 & \multicolumn{2}{c}{Mass\%} & \multicolumn{2}{c}{At.\%} \\
\cmidrule(lr){2-3} \cmidrule(lr){4-5}
Element & Before & After & Before & After \\
\midrule
B  & 45.9 & 50.6 & 54.2 & 58.8 \\
N  & 23.7 & 29.6 & 21.6 & 26.5 \\
O  & 29.0 & 18.2 & 23.2 & 14.3 \\
F  & 1.4  &      & 0.9  &      \\
Al & 0.1  & 0.0  & 0.1  & 0.0  \\
Cr &      & 0.4  &      & 0.1  \\
Fe &      & 0.4  &      & 0.1  \\
Ni &      & 0.7  &      & 0.1  \\
\bottomrule
\end{tabular}
\end{table}

\begin{figure}[!htbp]
\centering
\includegraphics[width=0.94\linewidth]{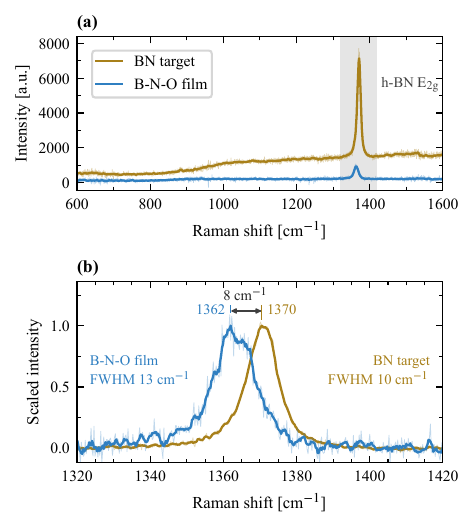}
\caption{The film line lies near 1362 cm$^{-1}$, about 8 cm$^{-1}$ below the h-BN line of the target at 1370 cm$^{-1}$, and stays narrow. Raman spectra of the hexagonal BN target and of the B-N-O film on the Cu witness foil, deposited in the same geometry as the films on the Ni membranes. (a) Spectra on a common intensity scale. (b) The shaded range of (a) on an expanded scale, with the sloping background under the line removed and each spectrum scaled to the height of its line. Pale curves are the measured spectra, dark curves their running averages.}
\label{fig:raman}
\end{figure}

The Raman spectra of Fig.~\ref{fig:raman} compare the BN target with the
film deposited on the Cu witness foil in the same geometry. Both show
the in-plane \(\mathrm{E_{2g}}\) line of hexagonal BN, at
\(1370\ \mathrm{cm^{-1}}\) for the target, as reported for h-BN
\citep{Geick1966}, and near \(1362\ \mathrm{cm^{-1}}\) for the film. The
film line stays narrow, \(13\) against \(10\ \mathrm{cm^{-1}}\) full
width at half maximum for the target, so the film contains
well-crystallized h-BN domains. Small crystallites would broaden the
line and shift it upwards \citep{Nemanich1981}; the observed
\(8\ \mathrm{cm^{-1}}\) downshift instead points to strain in the
grains, to their heating by the Raman laser, or to incorporated oxygen.
Together with the composition of Table~\ref{tab:eds-composition}, the
spectra show a boron-rich B-N-O film with crystalline h-BN domains in
disordered or oxidized boron-containing material.

The membranes were held at \(500\ \mathrm{^\circ C}\) for the 6--8 h
bake and the run. That is well below where PLD boron films change
structure: they deposit amorphous, their crystallinity starts to improve
only after vacuum annealing at \(800\ \mathrm{^\circ C}\), and
crystalline features appear at \(1200\ \mathrm{^\circ C}\), near the
crystallization temperature of amorphous boron, about
\(1160\ \mathrm{^\circ C}\) \citep{Dellasega2017}. After the exposure
the film showed the same plate-like grains
(Fig.~\ref{fig:sample-sem}(d)). These overlapping grains are what the
hydrogen meets on its way to the Ni (Section 4.1).

\subsection{3.3 The film lowers the plasma-driven flux by more than an
order of
magnitude}\label{the-film-lowers-the-plasma-driven-flux-by-more-than-an-order-of-magnitude}

\begin{figure}[!htbp]
\centering
\includegraphics[width=0.94\linewidth]{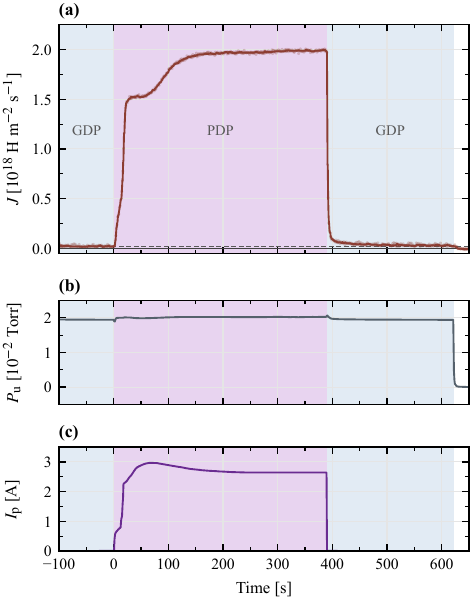}
\caption{On bare Ni the plasma-driven flux reaches three quarters of its final value within a minute of ignition and $2.0\times10^{18}\ \mathrm{H\ m^{-2}\ s^{-1}}$ within 2.5 min; it stays there until the discharge ends and falls within seconds. Bare Ni, reference discharge, the second of two on this membrane; the first, of 724 s, ended 6 min before it. (a) Permeation flux $J$; the dashed line marks its level just before ignition, the gas-driven flux, and the plasma-driven flux is the rise above it. (b) Upstream hydrogen pressure $P_\mathrm{u}$ measured with the capacitance manometer. (c) Plasma current $I_\mathrm{p}$. Time is counted from ignition; hydrogen was admitted at $-1518$ s, before the first discharge (Fig.~\ref{fig:gdp-before-after}). Shaded bands mark the hydrogen-only stages (GDP, pale blue) and the discharge (PDP, lilac).}
\label{fig:bare-ni-pdp-current}
\end{figure}

\begin{figure}[!htbp]
\centering
\includegraphics[width=0.94\linewidth]{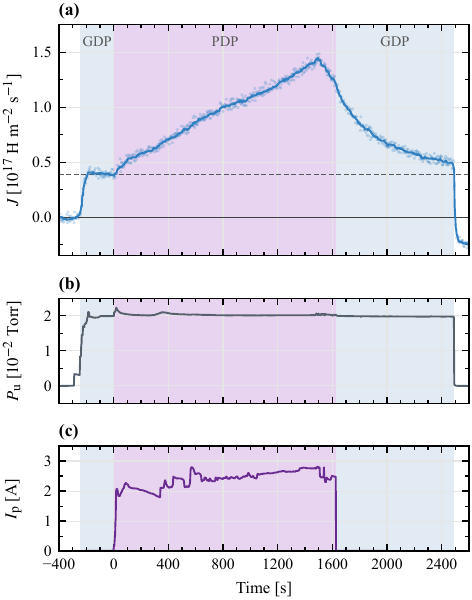}
\caption{Through the intact B-N-O film the plasma-driven flux rises slowly during most of the 1620-s discharge, to $1.1\times10^{17}\ \mathrm{H\ m^{-2}\ s^{-1}}$ above the dashed line near 1500 s, falls with the plasma current when the discharge becomes unstable near its end, and decays slowly afterwards to a level above the one before ignition. Intact film. (a) Permeation flux $J$, in units of $10^{17}\ \mathrm{H\ m^{-2}\ s^{-1}}$ against $10^{18}$ in Fig.~\ref{fig:bare-ni-pdp-current}; the dashed line marks its level just before ignition, the gas-driven flux, and the plasma-driven flux is the rise above it; after gas shutoff the flux falls below the zero taken before gas admission because the QMS background drifted over the run (Fig.~\ref{fig:gdp-before-after}(b)). (b) Upstream hydrogen pressure $P_\mathrm{u}$ measured with the capacitance manometer. (c) Plasma current $I_\mathrm{p}$. Time is counted from ignition. Shaded bands mark the hydrogen-only stages (GDP, pale blue) and the discharge (PDP, lilac); their outer edges mark hydrogen admission and shutoff.}
\label{fig:bn-pdp-current}
\end{figure}

\begin{figure}[!htbp]
\centering
\includegraphics[width=0.94\linewidth]{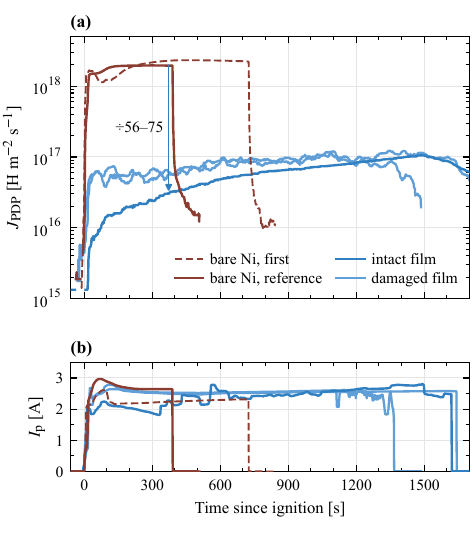}
\caption{Through bare Ni the plasma-driven flux exceeds $10^{18}\ \mathrm{H\ m^{-2}\ s^{-1}}$ within a minute of ignition and reaches about $2\times10^{18}$ within a few minutes; through the intact film it rises slowly over most of the discharge to about $1\times10^{17}$, and through the damaged film it jumps to about $6\times10^{16}$ within a minute, stays near $5\times10^{16}$ to about 300 s, and then climbs. (a) Plasma-driven flux $J_\mathrm{PDP}$, the increase of the permeation flux above its level just before ignition, against time since ignition: bare Ni, first discharge (dashed) and reference discharge (solid); intact film; damaged film, both discharge phases (light blue), each above its own level. The arrow marks the factor between bare Ni and the intact film at 390 s, 56--75 (Section 3.3). (b) Plasma current $I_\mathrm{p}$ on the same time axis. Flux traces are smoothed over 25 s.}
\label{fig:pdp-overlay}
\end{figure}

Table~\ref{tab:runs} lists the discharges.
Fig.~\ref{fig:bare-ni-pdp-current} shows the bare-Ni reference
discharge, Fig.~\ref{fig:bn-pdp-current} the discharge through the
intact film, and Fig.~\ref{fig:pdp-overlay} the plasma-driven flux of
all five discharges against time since ignition, on a logarithmic scale,
together with the plasma current. The median upstream pressure during
the discharges was \((2.02\)--\(2.08)\times10^{-2}\ \mathrm{Torr}\).

\begin{table}[!htbp]
\centering
\caption{Discharges. Duration $\Delta t$, plasma current $I_\mathrm{p}$, and plasma-driven flux $J_\mathrm{PDP}$ (increase above the level just before ignition) at 390 s after ignition, $J_{390}$, and at its maximum, $J_\mathrm{max}$, in $10^{16}\ \mathrm{H\ m^{-2}\ s^{-1}}$. Ranges cover the choices of background and gas-driven level (Section 2.4, Table S2) and, for the damaged film, both discharge phases, each above its own level before ignition. Median upstream hydrogen pressure during the discharges $(2.02$--$2.08)\times10^{-2}$ Torr; membrane temperature $500\ ^\circ$C, held within $0.5\ ^\circ$C during the discharges.}
\label{tab:runs}
\footnotesize
\setlength{\tabcolsep}{4pt}
\begin{tabular}{@{}lrlrr@{}}
\toprule
Membrane, discharge & $\Delta t$ [s] & $I_\mathrm{p}$ [A] & $J_{390}$ & $J_\mathrm{max}$ \\
\midrule
Bare Ni, first & 724 & 2.2--2.6 & 230 & 233 \\
Bare Ni, reference$^\mathrm{a}$ & 388 & 2.9 $\to$ 2.65 & 196--197$^\mathrm{b}$ & 197 \\
Intact film & 1620 & 2.0 $\to$ 2.8 & 3.1--3.5 & 10.5--11.8$^\mathrm{c}$ \\
Damaged film$^\mathrm{d}$ & 1642, 1366 & 2.5 & 5.4--7.0 & 12--15 \\
\bottomrule
\end{tabular}

\smallskip
{\footnotesize\raggedright $^\mathrm{a}$6 min after the first. $^\mathrm{b}$At the end of the discharge. $^\mathrm{c}$10.6 with the background taken before gas admission, at about 1500 s; 8.8--9.3 with the gas-driven level taken after the discharge (Table S2). $^\mathrm{d}$Two discharge phases.\par}
\end{table}

\textbf{Bare Ni.} In the reference discharge (\(388\ \mathrm{s}\);
\(I_\mathrm{p}\) \(2.9\ \mathrm{A}\) early in the discharge and
\(2.65\ \mathrm{A}\) at its end) the plasma-driven flux followed the
current as it ramped up after ignition and reached two thirds of its
final value within \(20\ \mathrm{s}\) and three quarters within a
minute. It rose by the last quarter, to
\(2.0\times10^{18}\ \mathrm{H\ m^{-2}\ s^{-1}}\), over the next 1.5 min
while the current eased, stayed there until the discharge ended, and
fell within seconds when it ended (Fig.~\ref{fig:bare-ni-pdp-current}).
The later part of the rise came with a change of the discharge and
probably reflects the plasma at the membrane rather than the membrane.
The first discharge on the same membrane, of \(724\ \mathrm{s}\) at
\(2.2\)--\(2.6\ \mathrm{A}\), ended 6 min before the reference discharge
started. In the first discharge the flux reached
\(1.8\times10^{18}\ \mathrm{H\ m^{-2}\ s^{-1}}\) within 30 s, fell by 40
\% within about 80 s while the current rose, and recovered over several
hundred seconds to a maximum of \(2.33\times10^{18}\); at
\(390\ \mathrm{s}\) after ignition it was \(2.30\times10^{18}\)
(Fig.~\ref{fig:pdp-overlay}). The two discharges on the bare membrane
thus gave \(2.0\) and \(2.3\times10^{18}\ \mathrm{H\ m^{-2}\ s^{-1}}\).

\textbf{Intact film.} Through the intact film the plasma-driven flux
rose slowly from ignition (Fig.~\ref{fig:bn-pdp-current}): it was
\((3.1\)--\(3.5)\times10^{16}\ \mathrm{H\ m^{-2}\ s^{-1}}\) at
\(390\ \mathrm{s}\), reached half of its maximum at about
\(680\ \mathrm{s}\), and reached its maximum,
\(1.06\times10^{17}\ \mathrm{H\ m^{-2}\ s^{-1}}\)
(\((1.05\)--\(1.18)\times10^{17}\) over the choices of Section 2.4), at
about \(1500\ \mathrm{s}\). Over the same period the plasma current rose
from \(2.0\) to \(2.8\ \mathrm{A}\). Between \(390\ \mathrm{s}\) and the
maximum the flux about tripled while the current gained about a quarter,
from \(2.2\) to \(2.8\ \mathrm{A}\), so the growing current does not
account for the rise. The flux was still rising when, about 120 s before
its end, the discharge became unstable and burned mostly in the cathode
box: the current fell to \(2.4\)--\(2.5\ \mathrm{A}\) and the flux fell
with it, so the maximum lies before the end of the discharge. After the
discharge the flux decayed with a half-time of about
\(160\ \mathrm{s}\), to a level above the one before ignition
(Fig.~\ref{fig:bn-pdp-current}), whereas on bare Ni it fell within
seconds.

\textbf{Damaged film.} Through the scratched film, in both discharge
phases (\(1642\) and \(1366\ \mathrm{s}\), \(I_\mathrm{p}\) about
\(2.5\ \mathrm{A}\), the second phase unstable near its end; supplement,
Fig.~S4), the plasma-driven flux reached about
\(6\times10^{16}\ \mathrm{H\ m^{-2}\ s^{-1}}\), half of its maximum,
within a minute and stayed near \(5\times10^{16}\) to about
\(300\ \mathrm{s}\). At \(390\ \mathrm{s}\) it was
\((5.4\)--\(7.0)\times10^{16}\) in the two phases, each above its own
level before ignition. It then climbed to maxima of
\((1.2\)--\(1.5)\times10^{17}\), after about \(1350\ \mathrm{s}\) in the
first phase and \(1100\ \mathrm{s}\) in the second, before falling
toward the end of each phase. After the first phase the flux decayed
with a half-time of about \(150\ \mathrm{s}\), after the second, which
ended unstably, of about \(30\ \mathrm{s}\). The prompt part, about 3 \%
of the bare-Ni flux and absent with the intact film, is hydrogen passing
through the open areas; the later climb resembles the rise through the
intact film (Fig.~\ref{fig:pdp-overlay}).

\textbf{Ratios.} At equal exposure time, \(390\ \mathrm{s}\) after
ignition, the plasma-driven flux was 56--75 times lower through the
intact film than through bare Ni and 28--43 times lower through the
damaged film. Against the first bare-Ni discharge, which at
\(390\ \mathrm{s}\) ran at the same plasma current as the discharge
through the intact film, \(2.2\ \mathrm{A}\), the intact film gives
65--75. The maxima of the plasma-driven flux through the intact and the
damaged film were 17--22 and 13--19 times lower than the bare-Ni
maximum, against either bare-Ni discharge and over the choices of
Section 2.4; against the bare-Ni reference the intact film gives 17--19.
By every measure the film lowered the plasma-driven flux by more than an
order of magnitude.

\subsection{3.4 The film does not reduce the gas-driven
flux}\label{the-film-does-not-reduce-the-gas-driven-flux}

\begin{figure}[!htbp]
\centering
\includegraphics[width=0.94\linewidth]{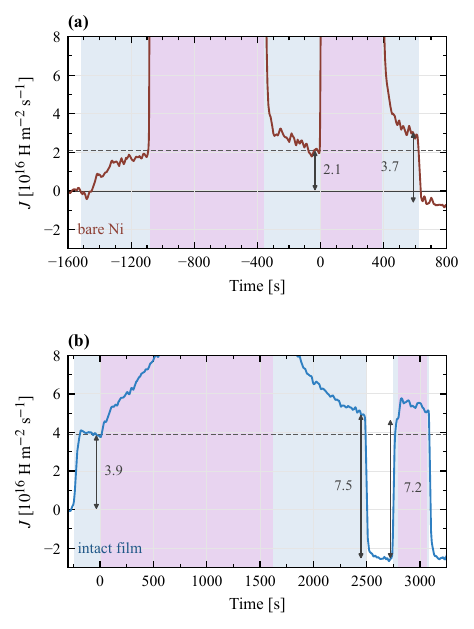}
\caption{Through the intact film the gas-driven flux is 1.4--2.2 times that through bare Ni, and on both membranes it is higher after the discharges than before them. Permeation flux $J$ on the same scale in both panels, in units of $10^{16}\ \mathrm{H\ m^{-2}\ s^{-1}}$ against $10^{18}$ in Fig.~\ref{fig:bare-ni-pdp-current} and $10^{17}$ in Fig.~\ref{fig:bn-pdp-current}: (a) bare Ni, through gas admission, both discharges and gas shutoff; (b) intact film, through gas admission, the discharge, gas shutoff and readmission. Time is counted from ignition (in (a), of the reference discharge). Pale blue, hydrogen on; lilac, the discharges, during which the flux leaves the frame; in (b) the second lilac band is an attempt at a second ignition after the gas was readmitted, which did not start a plasma at the membrane. The dashed lines mark the gas-driven level just before ignition. The arrows give, in the same units, that level above the zero and the steps at gas shutoff and readmission; the steps are measured against the gas-off level after shutoff, which lies below the zero taken before gas admission because the QMS background drifted over each run.}
\label{fig:gdp-before-after}
\end{figure}

Before ignition the gas-driven flux was
\((1.9\)--\(2.9)\times10^{16}\ \mathrm{H\ m^{-2}\ s^{-1}}\) through bare
Ni, \((3.9\)--\(4.3)\times10^{16}\) through the intact film and
\((2.9\)--\(4.9)\times10^{16}\) through the damaged film, with the
background taken before gas admission or drifting
(Fig.~\ref{fig:gdp-before-after}; supplement, Table S2 and Fig.~S5). The
intact film thus passed 1.4--2.2 times as much molecular hydrogen as
bare Ni, and the damaged film 1.2--2.3 times. The intact film reached
its level within about a minute of gas admission; bare Ni, before its
first discharge, approached its level with a time constant of about 2
min.

After the discharges the gas-driven flux was higher than before them on
both kinds of membrane (Fig.~\ref{fig:gdp-before-after}). Through the
intact film the steps at gas shutoff and readmission after the discharge
were \((7.2\)--\(7.5)\times10^{16}\), 1.8--1.9 times the step at gas
admission before it. On bare Ni the step at shutoff,
\(3.7\times10^{16}\), was 1.2--2.0 times the level before ignition. The
plasma-driven fluxes of Section 3.3 are taken above the level before
ignition; had the gas-driven part risen during the discharge to the
level it has afterwards, the maximum through the intact film would be
12--25 \% lower, \((8.8\)--\(9.3)\times10^{16}\) (supplement, Table S2),
and the contrast with bare Ni correspondingly larger.

\section{4. Discussion}\label{discussion}

\subsection{4.1 Gas-driven and plasma-driven hydrogen in bare and coated
Ni}\label{gas-driven-and-plasma-driven-hydrogen-in-bare-and-coated-ni}

Under gas alone, a \(50\ \mu\mathrm{m}\) Ni membrane at
\(773\ \mathrm{K}\) with H\textsubscript{2} at
\(2.0\times10^{-2}\ \mathrm{Torr}\) upstream would pass
\(3.3\times10^{18}\ \mathrm{H\ m^{-2}\ s^{-1}}\) if bulk diffusion
limited the flux \citep{Lee2013}. The measured gas-driven flux through
bare Ni is 1/100--1/180 of this (supplement, Fig. S5): it is limited by
the dissociative uptake of H\textsubscript{2} at the surface. The
recombination coefficient that the flux implies,
\((2\)--\(4)\times10^{-30}\ \mathrm{m^4\ s^{-1}}\), is close to the
\(3.9\times10^{-30}\ \mathrm{m^4\ s^{-1}}\) measured with deuterium on
as-received Ni foil at \(773\ \mathrm{K}\) \citep{Bidica2024}
(supplement, Section S6), and the dissolved hydrogen is nearly uniform
across the membrane, at about 0.7 of the Sieverts concentration
\(c_\mathrm{S}\) of the fill gas if the two faces are alike. Atoms and
ions from the plasma bypass the dissociative uptake, so a plasma-driven
flux is not bound by the gas pressure; its ceiling is the incident flux
itself, approached in superpermeation \citep{Livshits1990}. Here the
plasma-driven flux through bare Ni,
\((2.0\)--\(2.3)\times10^{18}\ \mathrm{H\ m^{-2}\ s^{-1}}\), is
\(0.2\)--\(0.4\) \% of the ion flux estimated in Section 2.3, far below
that ceiling; that it comes close to the diffusion-limited gas-driven
flux is a coincidence. With the same downstream face, it requires a
dissolved concentration of \(6\)--\(8\,c_\mathrm{S}\), 8--11 times that
under gas alone, since the flux leaving a face grows as the square of
the concentration. The bulk diffusion lag of the membrane,
\(d^2/6D\approx0.4\ \mathrm{s}\) at \(773\ \mathrm{K}\) \citep{Lee2013},
with \(d\) its thickness and \(D\) the diffusivity of hydrogen in Ni, is
far shorter than every observed rise time, so the observed dynamics come
from surface and film processes rather than from Ni bulk diffusion.

An uptake-limited flux scales with the Ni area that takes up
H\textsubscript{2}: a film that masked part of the Ni from the gas would
lower it in proportion. Through the intact film the gas-driven flux was
1.4--2.2 times that through bare Ni, and it reached its level within
about a minute of gas admission (Section 3.4). The film therefore does
not hinder the uptake of molecular hydrogen: the coated face takes up
H\textsubscript{2} faster than as-received Ni (Section 4.2). The
plate-like grains of the film (Fig.~\ref{fig:sample-sem}(c,d)) suggest
how. Molecular hydrogen passes between the overlapping grains and is
taken up on the Ni beneath them, or is dissociated at defects and edges
of the grains and passes into the Ni as atoms. The atoms and ions from
the plasma land on the grains instead: ions stop within a few nanometres
of the grain surface, and atoms recombine on the grain surfaces, which
an atom entering a gap between the grains strikes many times, and return
to the gas before reaching the Ni. Hydrogen implanted in a grain can
reach the Ni only through the solid, and the gaps that let the gas
through interrupt that path. The plasma-supplied hydrogen, which on bare
Ni bypasses the slow uptake, is thereby impeded or returned, and the
plasma-driven flux falls by more than an order of magnitude while the
gas-driven flux does not. The seal line, where the knife edge cuts the
film against the Cu gasket, lies outside the exposed area and cannot
carry the gas-driven flux.

The ordering is the reverse of that found for
TiB\textsubscript{2}-coated Kovar, where the coating reduced the
gas-driven flux about 45-fold and the plasma-driven flux only about
4-fold \citep{Kerst1985}. That coating was dense: molecular hydrogen
reached the substrate only through microcracks, while ions implanted
into the coating and diffused through it. A sputtered boron layer on
steel, with a permeability four orders of magnitude below that of the
steel, lowered the gas-driven permeation about tenfold
\citep{Houben2025}; a deuterium-containing boron layer made the same way
changed it by no measurable amount \citep{Houben2026}. The layer of
grains here is open to the gas and impedes the hydrogen supplied by the
plasma.

At the wall of a fusion device the neutral pressure is low, and the
hydrogen flux into the wall is plasma-driven \citep{Kuzmin2021NME}. A
boron-containing layer that behaves like the present film would lower
the flux of hydrogen isotopes into the metal beneath it by an order of
magnitude and delay it: through the \(1.7\ \mu\mathrm{m}\) film here the
plasma-driven flux reached half of its maximum only after about
\(680\ \mathrm{s}\). The hydrogen kept from the metal returns to the
plasma, as recycling flux, or stays in the layer (Section 4.2).

\subsection{4.2 Surface rate constants and the plasma flux reaching the
Ni}\label{surface-rate-constants-and-the-plasma-flux-reaching-the-ni}

\begin{figure}[!htbp]
\centering
\includegraphics[width=0.94\linewidth]{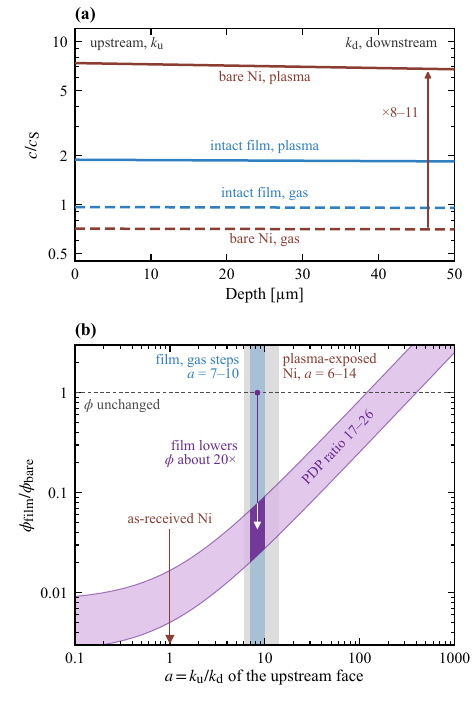}
\caption{With the rate constants of the faces obtained from the response of the gas-driven flux (Section 4.2), the film lowers the plasma flux absorbed into the Ni about twentyfold. One-layer model of the membrane, with the solubility and diffusivity of hydrogen in Ni from \cite{Lee2013}. (a) Dissolved hydrogen across the Ni, in units of the Sieverts concentration $c_\mathrm{S}$ of the fill gas, from the upstream face (rate constant $k_\mathrm{u}$) to the downstream face ($k_\mathrm{d}$), for bare Ni and the intact film under gas alone (dashed) and with the plasma (solid; intact film at the maximum of its plasma-driven flux); the arrow marks the rise in bare Ni when the plasma is on. (b) Ratio of the plasma fluxes absorbed into the Ni, $\phi_\mathrm{film}/\phi_\mathrm{bare}$, against $a=k_\mathrm{u}/k_\mathrm{d}$ of the upstream face. Violet band: $(1+a)/[(1+a_\mathrm{bare})\times(17$--$26)]$, from the measured plasma-driven ratio, 17--26 at the maximum through the film, and $a_\mathrm{bare}=6$--14. Blue band: $a=7$--10 from the gas steps through the intact film; it meets the violet band at $\phi_\mathrm{film}/\phi_\mathrm{bare}=0.02$--0.09 (dark). Grey band and the mark on the axis: $a$ of plasma-exposed bare Ni, 6--14, and of as-received bare Ni, 1. Dashed line: unchanged absorbed flux; the arrow runs from it to the centre of the dark range.}
\label{fig:one-layer-model}
\end{figure}

To separate what the surfaces do from what the plasma supplies, we
describe the Ni as one layer with a recombination rate constant on each
face, as in earlier analyses of plasma- and ion-driven permeation
through Ni \citep{CauseyBaskes1987, Nagasaki1988}. Bulk diffusion
through the membrane takes \(d^2/D\approx2\ \mathrm{s}\), and even under
plasma the dissolved hydrogen drops by only about a tenth across the Ni
(Fig.~\ref{fig:one-layer-model}(a)), so the dissolved hydrogen
concentration \(c\) is nearly uniform and changes as

\begin{equation}
d\,\frac{\mathrm{d}c}{\mathrm{d}t}=\phi+k_\mathrm{u} c_\mathrm{S}^2\,\frac{p}{p_0}-(k_\mathrm{u}+k_\mathrm{d})\,c^2,\qquad J=k_\mathrm{d} c^2,
\label{eq:one-layer}
\end{equation}

where \(k_\mathrm{u}\) and \(k_\mathrm{d}\) are the recombination rate
constants of the upstream and downstream faces, the upstream face takes
up H\textsubscript{2} at the pressure \(p\) at the rate
\(k_\mathrm{u} c_\mathrm{S}^2 p/p_0\) by detailed balance,
\(c_\mathrm{S}\) being the Sieverts concentration at the fill pressure
\(p_0\), and \(\phi\) is the plasma flux absorbed into the Ni. In steady
state the gas-driven flux is \(k_\mathrm{d} c_\mathrm{S}^2\,a/(1+a)\)
and the plasma-driven flux \(\phi/(1+a)\), with
\(a=k_\mathrm{u}/k_\mathrm{d}\). For the plasma-driven flux this is the
regime of Brice and Doyle in which recombination limits the release at
both faces \citep{BriceDoyle1987}.

The ratio \(a\) of a face follows from how fast the measured flux
answers a change of its supply. After gas admission the flux of the
model rises as \(\tanh^2(t/\tau)\), with
\(\tau=d/[k_\mathrm{d} c_\mathrm{S}\sqrt{a(1+a)}]\). Before its first
discharge the gas-driven flux through bare Ni approached its level with
a time constant of about 2 min (Section 3.4), the \(\tau\) that equal
faces (\(a=1\)) give with the solubility of hydrogen in Ni
\citep{Lee2013}. The plasma made the upstream face faster. When a
discharge ended, the measured flux fell to about a tenth within 5 s
(Fig.~\ref{fig:bare-ni-pdp-current}), whereas equal faces would take
more than 20 s, and the membrane released
\((0.4\)--\(0.8)\times10^{19}\ \mathrm{H\ m^{-2}}\) downstream, at most
two fifths of what equal faces release. A fall of this length is set by
recombination at the two faces, not by diffusion
(\(d^2/6D\approx0.4\ \mathrm{s}\)) or by the probe, which is pumped at
about \(31\ \mathrm{L\ s^{-1}}\) and followed the closing of a hydrogen
supply within about a second. With the plasma off the model gives
\(J=J_0/(1+t/\tau_0)^2\), with \(J_0\) the flux when the discharge ends
and \(\tau_0=d/[(1+a)\sqrt{k_\mathrm{d} J_0}]\), and a release of
\(d\sqrt{J_0/k_\mathrm{d}}/(1+a)\) downstream, \(k_\mathrm{d}\) being
that of the gas-driven flux before the first discharge. The fall and the
release give \(a=6\)--\(14\) for the plasma-exposed face. After the
discharges the flux fell within a few seconds of gas shutoff, as a face
at least this fast gives. A face this fast raises the gas-driven flux by
\(2a/(1+a)=1.7\)--\(1.9\); that through bare Ni rose 1.2--2.0-fold over
the discharges (Section 3.4). The plasma-driven flux through bare Ni is
then a seventh to a fifteenth of the absorbed flux,
\(\phi\approx(1.4\)--\(3.5)\times10^{19}\ \mathrm{H\ m^{-2}\ s^{-1}}\),
1.5--6.5 \% of the ion flux of Section 2.3. These are the rate constants
of the faces just after the plasma was switched off; if the plasma
itself drives hydrogen off the upstream face, \(\phi\) is larger.

Through the intact film the gas-driven flux followed each change of the
upstream pressure within about half a minute, before and after the
discharge (Fig.~\ref{fig:gdp-before-after}(b)): the coated face has
\(a=7\)--\(10\) (\(\tau=14\)--\(20\ \mathrm{s}\)), about ten times
faster than as-received Ni and as fast as plasma-exposed Ni. This is
faster than Ni like the bare as-received surface could take up
H\textsubscript{2} through the gaps between the grains, so
H\textsubscript{2} is dissociated on the grains, at their defects and
edges, or the Ni beneath them takes it up faster than the bare
as-received surface. Before the discharge, with \(k_\mathrm{d}\) as on
bare Ni, the gas-driven flux is \(2a/(1+a)\approx1.8\) times that
through bare Ni with equal faces; against bare Ni before its first
discharge 1.9--2.5 was measured (supplement, Section S8). After the
discharge the same response times hold at about twice the level (Section
3.4). In the model this rise is not in \(a\), which was already large,
but in \(k_\mathrm{d} c_\mathrm{S}^2\): the downstream face also became
faster during the run, as it would if the hydrogen passing through the
membrane removed oxygen from a face that had only been baked. The
plasma-driven flux, \(\phi/(1+a)\), depends only on the ratio \(a\). The
values of \(a\) scale with the hydrogen solubility of Ni.

For the plasma-driven flux the model fixes only the product
\((\phi_\mathrm{bare}/\phi_\mathrm{film})(1+a_\mathrm{film})/(1+a_\mathrm{bare})\),
which equals the measured ratio of the plasma-driven fluxes: 17--26 at
the maximum through the film, the upper end with the gas-driven level
taken after the discharge. Fig.~\ref{fig:one-layer-model}(b) shows what
this leaves open: every value of \(a\) for the film face under plasma
goes with one ratio of the absorbed fluxes (violet band). The gas steps
after the discharge give the film face the same \(a\) as before it,
7--10 (blue band): the plasma did not leave the film face faster, as it
did the bare Ni. With the film face as fast under plasma as under gas,
where the two bands cross, the film lowers the plasma flux absorbed into
the Ni about twentyfold (11--50-fold,
\(\phi_\mathrm{film}/\phi_\mathrm{bare}=0.02\)--\(0.09\)); an unchanged
absorbed flux (dashed line) would need \(a_\mathrm{film}=120\)--\(390\)
under plasma.

With these rate constants the Ni follows a change of its supply within
seconds, whereas through the intact film the flux rose over
\(10^3\ \mathrm{s}\) and decayed after the discharge with a half-time of
about \(160\ \mathrm{s}\): the plasma hydrogen reaches the Ni through
the film, which stores or transports it (the energy of hydrogen at the
surfaces is sketched in the supplement, Fig. S6). The coated membrane is
a composite system whose elements may include

\begin{enumerate}
\def\labelenumi{\arabic{enumi}.}
\tightlist
\item
  hydrogen diffusion and solubility in the B-N-O grains,
\item
  trapping in amorphous B-N-O or defective h-BN,
\item
  transfer at the film/Ni interface,
\item
  changes of the grain surfaces under plasma, such as the loss of oxygen
  and the Cr and Fe deposit seen by EDS (Section 3.2), which change
  recombination and uptake.
\end{enumerate}

Trapping-dominated transients of this kind have a gas-driven precedent:
deuterium permeation through ion-beam-deposited BN films showed
structure-sensitive transients, with hexagonal-structure films trapping
more deuterium and responding more slowly than cubic ones
\citep{Checchetto1997}. Under plasma-driven loading, the
TiB\textsubscript{2}-coated membranes rose toward steady state three
orders of magnitude more slowly than the bare substrate; this was
described as implantation into the coating followed by diffusion through
it \citep{Kerst1985}. The slow rise through the intact film here is
consistent with the same picture. A slow change exists on bare Ni too:
in the first discharge the flux fell by 40 \% after its early maximum,
while the current rose, and recovered over several hundred seconds,
which points to a slow change of the upstream Ni surface under plasma or
of the plasma at the membrane. The proportions differ: on bare Ni two
thirds of the final flux arrive within 20 s, through the intact film 7
\% within a minute and a fifth within 300 s. Through the damaged film
half arrives within a minute through the open areas and the rest with
the slow rise through the remaining film.

The transient through the intact film is what a multilayer model of the
layer of grains on Ni has to reproduce; together with the film thickness
and composition of Section 3, the transient constrains the diffusivity
and trapping of hydrogen in the film.

\section{5. Conclusions}\label{conclusions}

Pulsed laser deposition from a hexagonal BN target gave
micrometre-thick, boron-rich B-N-O films of overlapping plate-like
grains, with 15--23 at.\% oxygen and crystalline h-BN domains. On
\(50\ \mu\mathrm{m}\) Ni membranes at \(500\ \mathrm{^\circ C}\) and
\(2.0\times10^{-2}\ \mathrm{Torr}\) (2.7 Pa) hydrogen, an intact film
lowered the plasma-driven permeation flux 56--75-fold at 390 s after
ignition and a damaged film 28--43-fold, and at their maxima the films
lowered it 13--22-fold, while the gas-driven flux was not reduced.
Through the intact film the plasma-driven flux built up over the 27-min
discharge; through the damaged film part of it arrived within a minute,
through the open areas.

On bare Ni the gas-driven flux is limited by dissociative uptake, at
1/100--1/180 of the diffusion-limited flux, and the plasma, which
bypasses this step, raises the dissolved hydrogen concentration about
tenfold. The film does not hinder the uptake of molecular hydrogen but
impedes or returns the hydrogen supplied by the plasma, as a layer of
overlapping grains would, with the gas passing between the grains and
the plasma particles landing on them. The plasma makes the upstream face
of bare Ni recombine about ten times faster than the downstream face,
and the film face exchanges H\textsubscript{2} with the gas as fast as
that, before and after the discharge. In a one-layer model with the film
face equally fast under plasma, the plasma flux reaching the Ni through
the film at its maximum, 25 min into the discharge, is about a twentieth
of that absorbed by bare Ni; it builds up over the discharge as the film
stores or transports hydrogen. On a plasma-facing wall a
boron-containing layer of this kind would lower and delay the
plasma-driven flux of hydrogen isotopes into the wall material, while
leaving it open to the molecular gas.

\section{Funding}\label{funding}

This work was financially supported by the National Institute for Fusion
Science (NIFS) Collaboration Research Program NIFS25KSPT013. The funder
had no role in the study design; collection, analysis, or interpretation
of data; preparation of the manuscript; or the decision to submit the
work for publication.

\section{Data availability}\label{data-availability}

The data that support the findings of this study are available from the
corresponding author upon reasonable request.

\section{CRediT author statement}\label{credit-author-statement}

Conceptualization: Kuzmin. Formal analysis: Kuzmin, Dochi. Funding
acquisition: Kuzmin, Hasuo, Masuzaki. Investigation: Dochi, Yamamoto,
Kawabata, Hayashi. Methodology: Kuzmin. Project administration: Kuzmin,
Masuzaki. Resources: Shikama, Kawate, Onchi, Hasuo, Hanada. Supervision:
Kuzmin, Hasuo. Writing -- original draft: Kuzmin. Writing -- review and
editing: Kuzmin, Dochi, Shikama, Kawate, Onchi, Hasuo, Hanada, Masuzaki.

\section{Declaration of competing
interest}\label{declaration-of-competing-interest}

The authors declare that they have no known competing financial
interests or personal relationships that could have appeared to
influence the work reported in this paper.

\section{Declaration of generative AI and AI-assisted technologies in
the manuscript preparation
process}\label{declaration-of-generative-ai-and-ai-assisted-technologies-in-the-manuscript-preparation-process}

During the preparation of this work, the authors used OpenAI Codex and
Anthropic Claude to improve the language, clarity, and organization of
the manuscript. After using these tools, the authors reviewed and edited
the content as needed and take full responsibility for the content of
the published article.

\section{Appendix A. Supplementary
data}\label{appendix-a.-supplementary-data}

The supplementary material (Sections S1--S8, Figures S1--S6 and Tables
S1--S3) is included at the end of this file.

\bibliography{references.bib}

\end{document}


\begin{frontmatter}

\title{Supplementary material to: Plasma-driven hydrogen permeation through pulsed-laser-deposited B-N-O films on nickel}

\author[ku]{Arseniy A. Kuzmin\corref{cor1}}
\ead{arseniy.a.kuzmin@gmail.com}
\author[ku]{Shusuke Dochi}
\author[ku]{Haruto Yamamoto}
\author[ku]{Rei Kawabata}
\author[ku]{Jinya Hayashi}
\author[ku]{Taiichi Shikama}
\author[qst]{Tomoko Kawate}
\author[riam]{Takumi Onchi}
\author[ku]{Masahiro Hasuo}
\author[riam]{Kazuaki Hanada}
\author[nifs,sokendai]{Suguru Masuzaki}

\cortext[cor1]{Corresponding author.}

\address[ku]{Graduate School of Engineering, Kyoto University, Kyoto, Japan}
\address[qst]{National Institutes for Quantum Science and Technology, 801-1 Mukoyama, Naka, Ibaraki 311-0193, Japan}
\address[riam]{Research Institute for Applied Mechanics, Kyushu University, Kasuga 816-8580, Japan}
\address[nifs]{National Institute for Fusion Science, 322-6 Oroshi-cho, Toki, Gifu 509-5292, Japan}
\address[sokendai]{The Graduate Institute for Advanced Studies, SOKENDAI, 322-6 Oroshi-cho, Toki, Gifu 509-5292, Japan}

\end{frontmatter}

\section{S1. Raman spectrometer}\label{s1.-raman-spectrometer}

\begin{figure*}[!tp]
\centering
\suppgraphics{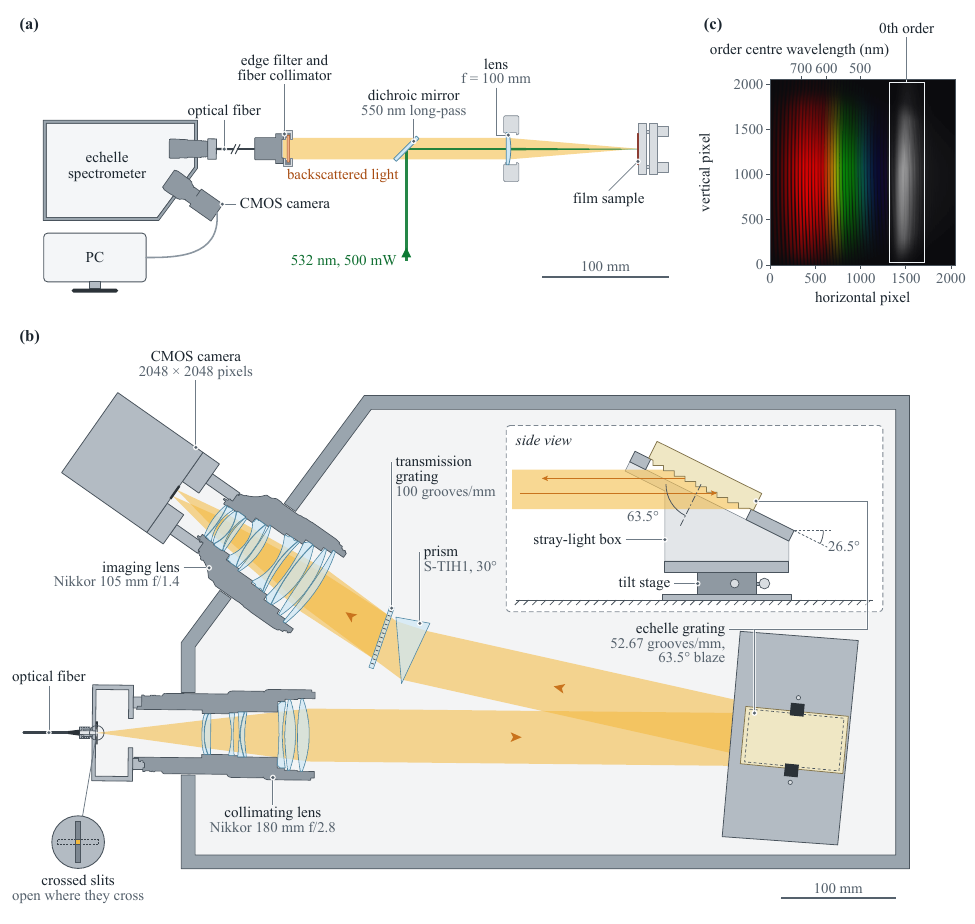}
\caption{Raman spectrometer. (a) Excitation and collection optics, plan view. The 532 nm laser beam (500 mW) is reflected by a long-pass dichroic mirror (550 nm cut-on) onto the optical axis and focused by a plano-convex lens ($f=100\ \mathrm{mm}$) onto the film, which stands in air in a mirror mount. The same lens collimates the backscattered light; the dichroic mirror transmits the Raman light, a 532 nm long-pass edge filter removes the remaining laser light, and a fiber collimator couples the light into the optical fiber to the echelle spectrometer. (b) Echelle spectrometer, plan view to scale; arrowheads give the direction of the light. The light leaves the fiber through two crossed slits in the focal plane of the collimating lens. The echelle grating returns it near Littrow, about 12$^\circ$ from the incoming beam in the plane of the table; a prism and a transmission grating separate the orders, and the imaging lens focuses them on the CMOS camera. The beam is drawn for one wavelength, 600 nm, with the 0th and 1st orders of the transmission grating. Inset, side view: the echelle grating lies ruled face down over a window in the sloping roof of its stray-light box, at 26.5$^\circ$ to the table, so that the horizontal beam meets the ruled face at the blaze angle, 63.5$^\circ$ from its normal; the grating disperses in this vertical plane. (c) Camera image of a tungsten-halogen lamp in an integrating sphere. The near-vertical stripes are the echelle orders, each shown in the colour of its centre wavelength (dark red beyond 700 nm); the top axis gives that wavelength. The 0th order of the transmission grating, which the prism alone disperses, is shown in white.}
\label{fig:s-spectrometer}
\end{figure*}

The Raman spectra of Section 3.2 of the main text were taken with the
laboratory's echelle Raman spectrometer (Fig.~\ref{fig:s-spectrometer}),
a camera-lens echelle spectrometer of the design of Shinohara et al.
\citep{Shinohara2015} adapted to Raman spectroscopy: the 532 nm line of
a diode-pumped solid-state laser (Spectra-Physics Millennia eV) at
\(500\ \mathrm{mW}\), a long-pass dichroic mirror (Thorlabs DMLP550, 550
nm cut-on) and a plano-convex lens (\(f=100\ \mathrm{mm}\)) in
backscattering, a 532 nm long-pass edge filter, and an echelle
spectrometer, calibrated over 521--673 nm, with a CMOS camera (Hamamatsu
C11440-22C, \(2048\times2048\) pixels). The film was measured in air,
placed at the focus of the lens. Each spectrum accumulates 18 frames of
10 s, about 3 min in all, and the 500 mW is the output of the laser, not
the power at the sample.

\section{S2. Plasma parameters and ion
flux}\label{s2.-plasma-parameters-and-ion-flux}

Langmuir-probe sweeps were taken in the same source with a tungsten
wire, \(0.5\ \mathrm{mm}\) in diameter and \(4\ \mathrm{mm}\) exposed,
on the tip of the permeation probe beside the Ni membrane, swept at
\(1\ \mathrm{Hz}\) against ground, in hydrogen at
\((2.1\)--\(2.2)\times10^{-2}\ \mathrm{Torr}\) and a plasma current of
\(2.1\ \mathrm{A}\). Table~\ref{tab:s-plasma} gives the electron
temperature from the slope of the electron-retardation region and the
electron density from the electron current at the knee, and the Bohm
flux of hydrogen ions to the membrane,
\(\Gamma_\mathrm{i}=0.61\,n_\mathrm{e}\sqrt{kT_\mathrm{e}/m_\mathrm{i}}\),
for H\textsuperscript{+} and for H\textsubscript{3}\textsuperscript{+}
ions counted as three atoms each. The plasma-driven flux through bare
Ni, \((2.0\)--\(2.3)\times10^{18}\ \mathrm{H\ m^{-2}\ s^{-1}}\), is
\(0.2\)--\(0.4\) \% of this ion flux.

\begin{table}[!htbp]
\centering
\setlength{\tabcolsep}{3pt}
\caption{Plasma parameters from Langmuir-probe sweeps in the same source beside the membrane, and the Bohm flux of hydrogen to the membrane. H\textsubscript{2} at $(2.1$--$2.2)\times10^{-2}$ Torr, $I_\mathrm{p}=2.1$ A.}
\label{tab:s-plasma}
\footnotesize
\begin{tabular}{@{}lr@{}}
\toprule
Electron temperature $T_\mathrm{e}$ & 9 eV (6--14 eV over 8 sweeps) \\
Electron density $n_\mathrm{e}$ & $3\times10^{16}$ m$^{-3}$ ($(2.4$--$3.4)\times10^{16}$) \\
Bohm flux, H\textsuperscript{+} & $5.4\times10^{20}$ H m$^{-2}$ s$^{-1}$ \\
Bohm flux, H\textsubscript{3}\textsuperscript{+} (three atoms each) & $9.3\times10^{20}$ H m$^{-2}$ s$^{-1}$ \\
Plasma-driven flux through bare Ni & $(2.0$--$2.3)\times10^{18}$ H m$^{-2}$ s$^{-1}$ \\
\bottomrule
\end{tabular}
\end{table}

\section{S3. Zero level and gas-driven
level}\label{s3.-zero-level-and-gas-driven-level}

\begin{figure*}[!tp]
\centering
\suppgraphics{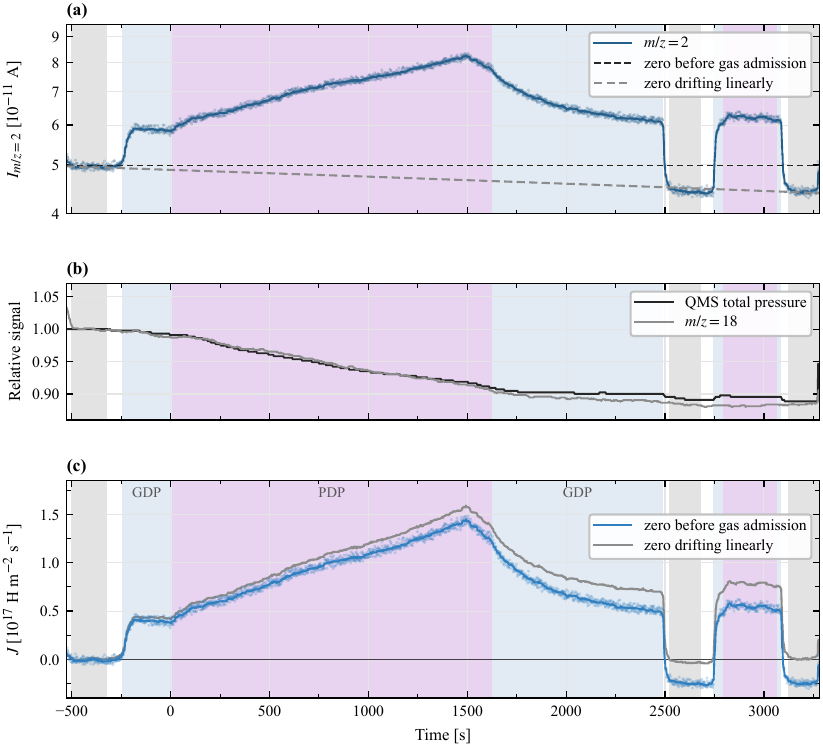}
\caption{The whole intact-film run. (a) Ion current at $m/z=2$ with the two zero levels: constant, from a 50-s window before gas admission, and drifting, fitted linearly through the gas-off stretches shaded grey, 180 s before gas admission and two after shutoff. (b) QMS total pressure and the signal at $m/z=18$, relative to their values before gas admission. (c) Permeation flux $J$ with each zero level; with the zero before gas admission it is the trace of Figs.~5 and 7(b) of the main text. Time is counted from ignition; pale blue, hydrogen on; lilac, the discharge and, after the gas was readmitted, an attempt at a second ignition, which did not start a plasma at the membrane.}
\label{fig:s-intact-record}
\end{figure*}

The zero level of the flux is the background at \(m/z=2\), taken before
gas admission, after gas shutoff, or as a line drifting linearly from
the one to the other. Fig.~\ref{fig:s-intact-record} shows the whole
intact-film run: the signal at \(m/z=2\) from before gas admission to
after the gas was readmitted, the QMS total pressure and the signal at
\(m/z=18\), and the flux with the zero level taken as constant or
drifting. Table~\ref{tab:s-windows} gives the gas-driven level and the
maximum of the plasma-driven flux for every zero level and for three
intervals before ignition over which the gas-driven level was read, for
bare Ni and the intact film. For the damaged film the same intervals
were used and one of 280 s ending 20 s before ignition, with the
drifting zero level. The gas-driven level of the intact film is above
that of bare Ni under every choice. The plasma-driven maximum of the
intact film is
\((10.5\)--\(11.8)\times10^{16}\ \mathrm{H\ m^{-2}\ s^{-1}}\) over these
choices, and \((8.8\)--\(9.3)\times10^{16}\) with the gas-driven level
taken after the discharge; that of the bare-Ni reference discharge is
\((196.2\)--\(197.8)\times10^{16}\).

\begin{table*}[!tp]
\centering
\caption{Gas-driven level before ignition, $J_\mathrm{GDP}$, and maximum of the plasma-driven flux, $J_\mathrm{max}$, in $10^{16}$ H m$^{-2}$ s$^{-1}$, for each zero level (bare Ni: the reference discharge); ranges over the three intervals before ignition in which the gas-driven level was read (50 s ending 10 s before ignition, 110 s ending 10 s before, and 120 s for bare Ni or 140 s for the intact film ending 60 s before) and over the mean and the median of $J$ in each.}
\label{tab:s-windows}
\footnotesize
\begin{tabular}{@{}llrr@{}}
\toprule
Membrane & Zero level & $J_\mathrm{GDP}$ & $J_\mathrm{max}$ \\
\midrule
Bare Ni & zero before gas admission & 1.86--2.53 & 196.2--197.7 \\
 & zero after gas shutoff & 2.51--3.19 & 196.2--197.7 \\
 & zero drifting linearly from before to after & 2.34--2.93 & 196.3--197.8 \\
Intact film & zero before gas admission & 3.87--4.02 & 10.5--10.6 \\
 & zero after gas shutoff & 6.30--6.45 & 10.5--10.6 \\
 & zero drifting linearly from before to after & 4.17--4.29 & 11.5--11.8 \\
 & gas-driven window after the discharge$^\mathrm{a}$ & 5.2--7.6 & 8.8--9.3 \\
\bottomrule
\end{tabular}

\smallskip
{\footnotesize\raggedright $^\mathrm{a}$The gas-driven level taken from the gas-on stretch after the discharge instead of before ignition, over the zero levels above: the case of Section 3.4, not part of the ranges of Section 3.3.\par}
\end{table*}

\section{S4. Composition of the
films}\label{s4.-composition-of-the-films}

Table~\ref{tab:s-eds} collects the EDS compositions of the films of the
series: the film on the Cu witness foil, three as-deposited films on Ni
foils, and the coated membrane of Table 1 of the main text before and
after the plasma exposure.

\begin{table*}[!tp]
\centering
\caption{EDS map-sum composition of films of the series, at.\%; light elements are semi-quantitative.}
\label{tab:s-eds}
\footnotesize
\begin{tabular}{@{}lrrrl@{}}
\toprule
Film & B & N & O & Other \\
\midrule
Cu witness foil, as deposited & 55.5 & 28.7 & 14.8 & C 1.0 \\
Ni foil 1, as deposited & 53.0 & 25.7 & 19.5 & Ni 1.8 \\
Ni foil 2, as deposited & 52.4 & 28.6 & 17.1 & C 1.8, Ni 0.2 \\
Ni foil 3, as deposited & 52.1 & 26.0 & 19.3 & C 2.4, Ni 0.2 \\
Coated membrane, before plasma & 54.2 & 21.6 & 23.2 & F 0.9, Al 0.1 \\
Coated membrane, after plasma & 58.8 & 26.5 & 14.3 & Cr 0.1, Fe 0.1, Ni 0.1 \\
\bottomrule
\end{tabular}
\end{table*}

\section{S5. The damaged film}\label{s5.-the-damaged-film}

\begin{figure*}[!tp]
\centering
\suppgraphics{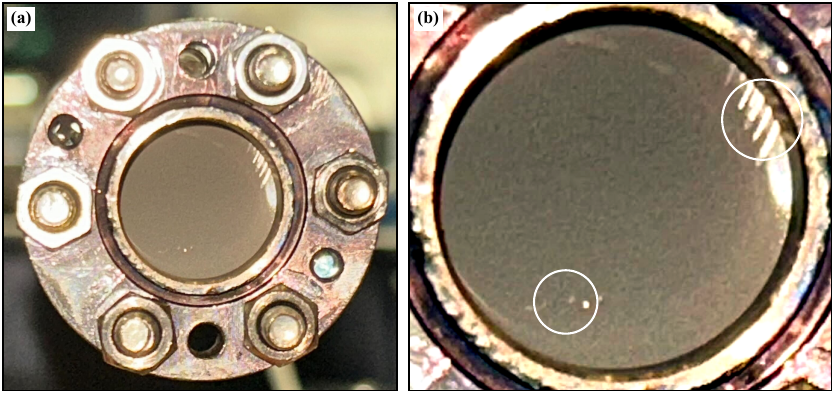}
\caption{The scratched coated membrane mounted in the probe flange, before its run. (a) The flange; (b) the membrane, contrast enhanced. Circles mark short parallel scratches near the edge and a few bright spots, where Ni is exposed.}
\label{fig:s-damaged-photo}
\end{figure*}

\begin{figure*}[!tp]
\centering
\suppgraphics{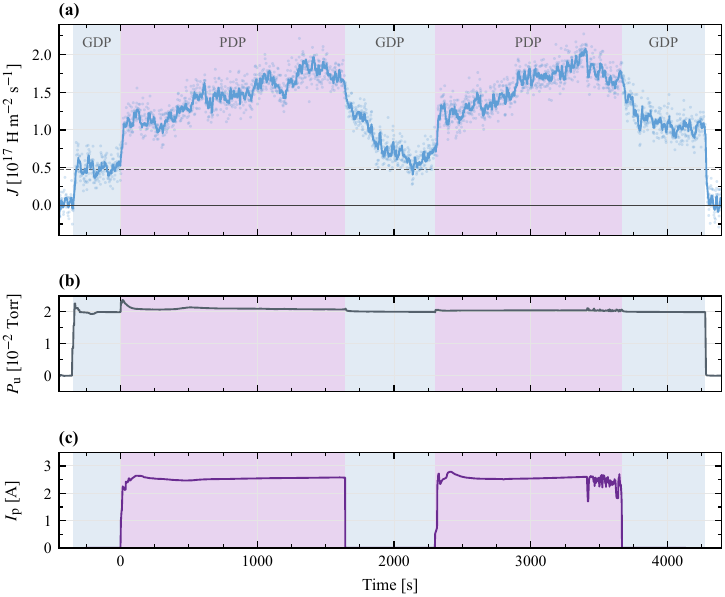}
\caption{Through the damaged film the plasma-driven flux jumps within a minute of each ignition and then climbs, in both discharge phases. (a) Permeation flux $J$, with the zero level drifting linearly from before gas admission to after shutoff; the dashed line marks its level before the first ignition, the gas-driven flux, and the plasma-driven flux is the rise above it. In Section 3.3 and Table 2 of the main text each phase is taken above its own level before ignition. (b) Upstream hydrogen pressure $P_\mathrm{u}$. (c) Plasma current $I_\mathrm{p}$. Time from the first ignition; shaded bands mark the hydrogen-only stages (GDP, pale blue) and the discharges (PDP, lilac); their outer edges mark hydrogen admission and shutoff.}
\label{fig:s-damaged-run}
\end{figure*}

The film of the second coated membrane was scratched when the membrane
was mounted (Fig.~\ref{fig:s-damaged-photo}): short parallel scratches
near one edge and a few spots expose the Ni.
Fig.~\ref{fig:s-damaged-run} shows its discharge in two phases, with the
gas-driven stages before, between and after them.

\section{S6. The fluxes against literature values for
Ni}\label{s6.-the-fluxes-against-literature-values-for-ni}

\begin{figure*}[!tp]
\centering
\suppgraphics{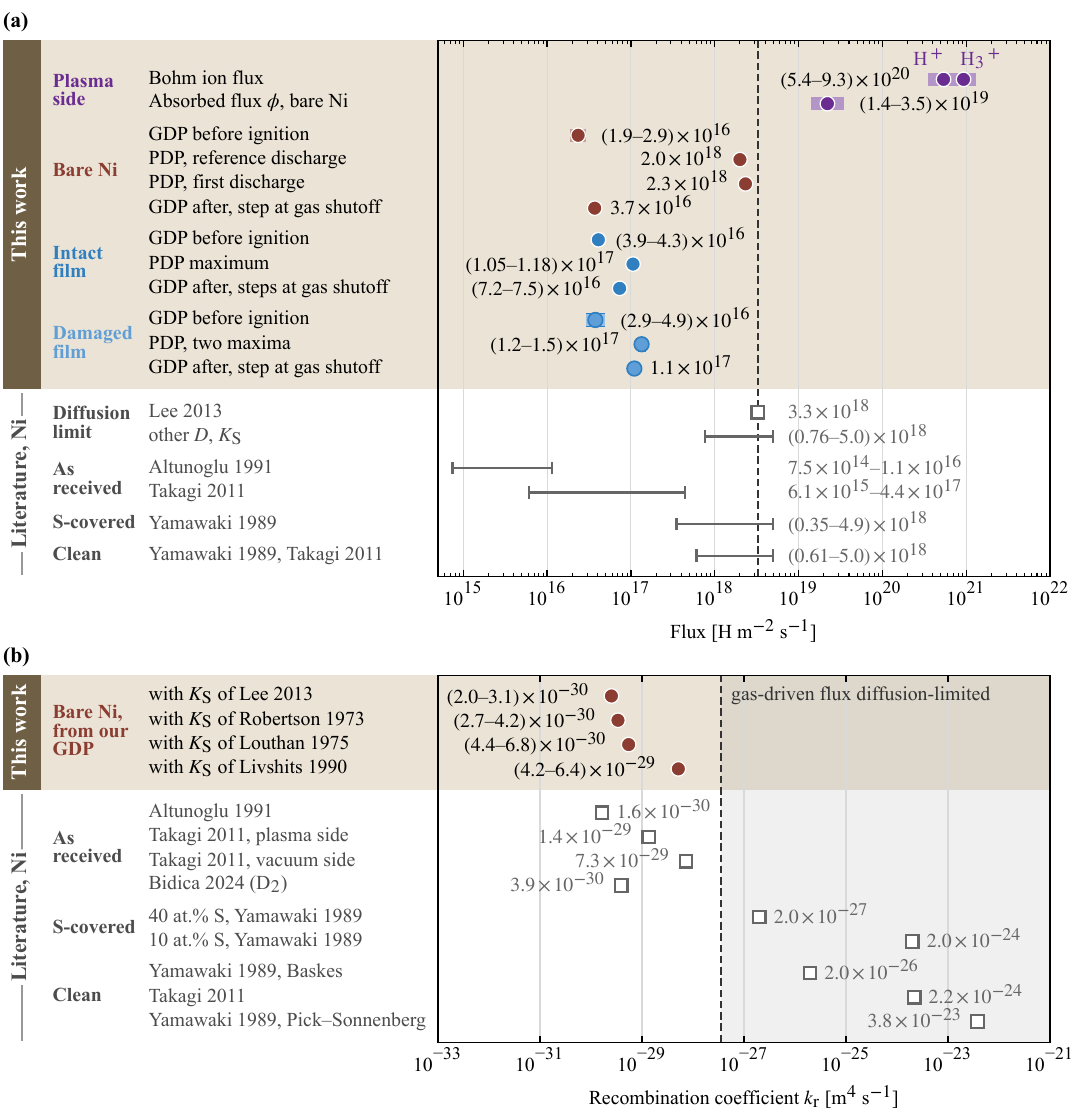}
\caption{Fluxes and recombination coefficients of this work (shaded rows) against literature values for Ni at 773 K and 2.67 Pa, each with its value. (a) Fluxes, counted in H atoms. This work, plasma side: the Bohm ion flux of Table~\ref{tab:s-plasma} (points: H\textsuperscript{+}, and H\textsubscript{3}\textsuperscript{+} counted as three atoms each; bar: over the measured $T_\mathrm{e}$ and $n_\mathrm{e}$), and the plasma flux absorbed into bare Ni, $\phi=(1+a)J_\mathrm{PDP}=(1.4$--$3.5)\times10^{19}$ H m$^{-2}$ s$^{-1}$, with $a=6$--14 for the plasma-exposed face (Section 4.2 of the main text) and $J_\mathrm{PDP}$ of both bare-Ni discharges; below it, the gas-driven (GDP) and plasma-driven (PDP) fluxes through the three membranes (Sections 3.3 and 3.4 of the main text), the rows ``GDP after'' giving the step at gas shutoff. Literature: the diffusion-limited gas-driven flux from the permeability of Lee et al.\ \cite{Lee2013} (dashed line), and from the diffusivities \cite{Volkl1978,Louthan1975,Hill1955,Livshits1990} combined with the solubilities \cite{Delaporte2023,Louthan1975,Livshits1990}; below it, the surface-limited gas-driven flux, with equal recombination coefficients on both faces, from the coefficients of (b): as-received \cite{Altunoglu1991,Takagi2011}, sulphur-covered \cite{Yamawaki1989} and clean Ni, the last from the clean-surface models of Yamawaki et al.\ (Baskes and Pick--Sonnenberg) \cite{Yamawaki1989} and Takagi et al.\ \cite{Takagi2011}, each over the same diffusivities and solubilities. (b) Recombination coefficient $k_\mathrm{r}$, with $J=k_\mathrm{r}c^2$ and $c_\mathrm{S}=K_\mathrm{S}\sqrt{p}$. This work: the value that our gas-driven flux through bare Ni implies, $k_\mathrm{r}=2J_\mathrm{GDP}/(K_\mathrm{S}^2p)$, computed with the solubility $K_\mathrm{S}$ of each of four sources \cite{Lee2013,Delaporte2023,Louthan1975,Livshits1990}, that of Robertson (1973) as tabulated in the database \cite{Delaporte2023}. Literature: published values for as-received \cite{Altunoglu1991,Takagi2011,Bidica2024}, sulphur-covered \cite{Yamawaki1989} and clean Ni \cite{Yamawaki1989,Takagi2011}. Right of the dashed line (for the permeability of Lee et al.), $k_\mathrm{r}K_\mathrm{S}^2p/2$ exceeds the diffusion limit, and the gas-driven flux would be diffusion-limited.}
\label{fig:s-rate-ladder}
\end{figure*}

Fig.~\ref{fig:s-rate-ladder} places the measured fluxes (Sections 3.3
and 3.4 of the main text) and those derived in its Sections 4.1 and 4.2
on one axis with the values that literature data for Ni give at
\(773\ \mathrm{K}\) and \(2.67\ \mathrm{Pa}\): the diffusion-limited
gas-driven flux from the permeability \citep{Lee2013} and other
diffusivity-solubility pairs, and the surface-limited flux from
published recombination coefficients. The recombination coefficient
\(k_\mathrm{r}\) is the rate constant that Section 4.2 of the main text
calls \(k_\mathrm{u}\) and \(k_\mathrm{d}\) for the two faces. The
measured gas-driven flux through bare Ni is 1/100--1/180 of the
diffusion-limited flux from the permeability and agrees with the
coefficients of as-received Ni surfaces
\citep{Altunoglu1991, Takagi2011}: the recombination coefficient this
flux implies, \((2\)--\(4)\times10^{-30}\ \mathrm{m^4\ s^{-1}}\) with
the solubilities of Lee et al.~and of Robertson (the latter as tabulated
in the database \citep{Delaporte2023}), is close to the
\(3.9\times10^{-30}\ \mathrm{m^4\ s^{-1}}\) measured with deuterium on
an as-received Ni foil at 773 K \citep{Bidica2024}. Clean-surface
coefficients \citep{Yamawaki1989, Takagi2011} would make the flux
diffusion-limited.

\section{S7. Hydrogen at the surfaces of bare and coated
Ni}\label{s7.-hydrogen-at-the-surfaces-of-bare-and-coated-ni}

\begin{figure*}[!tp]
\centering
\suppgraphics{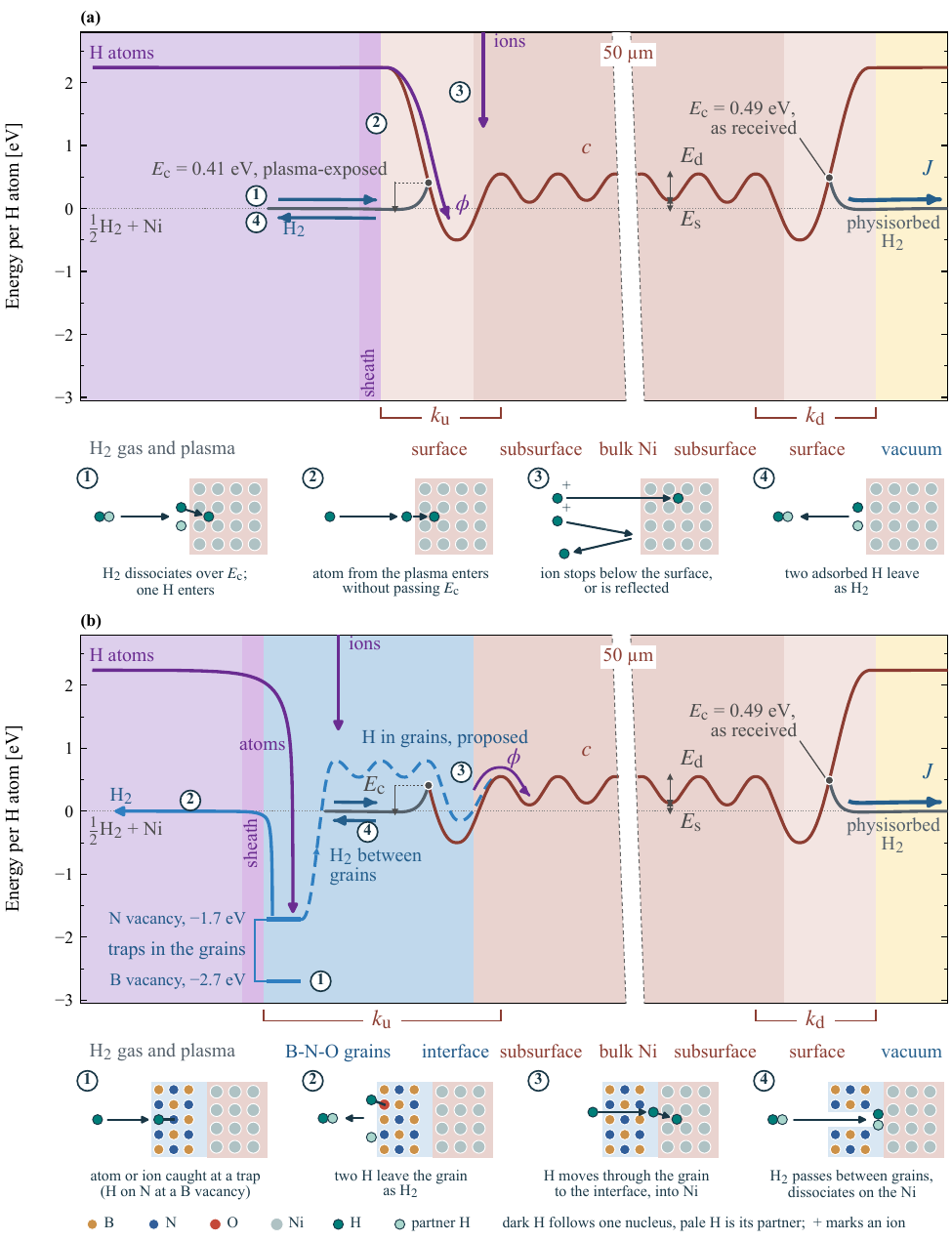}
\caption{Energy of a hydrogen atom across the membrane at 773 K, counted from $\frac{1}{2}$H\textsubscript{2} + Ni, on one scale in both panels; positions along the membrane are schematic. Grey: H\textsubscript{2}, at half the energy of the molecule; dots: its crossing $E_\mathrm{c}$ with the curve of the H atom. Solid curves and levels are measured or computed; dashed ones are proposed. (a) Bare Ni: the crossing is lower on the plasma-exposed upstream face than on the downstream face, and atoms from the plasma arrive 2.24 eV, half the dissociation energy of H\textsubscript{2}, above $\frac{1}{2}$H\textsubscript{2}. (b) Coated Ni: the grains hold hydrogen in traps 1.7 and 2.7 eV below $\frac{1}{2}$H\textsubscript{2}. Under each panel, four elementary events, numbered as on the curve. The brackets $k_\mathrm{u}$ and $k_\mathrm{d}$ span the upstream and downstream faces, to which the one-layer model of Fig.~8 of the main text gives one rate constant each; in (b) the upstream face comprises the grains and the Ni beneath them. $\phi$, the plasma flux absorbed into the Ni; $c$, the dissolved concentration; $J$, the permeation flux; $E_\mathrm{s}$ and $E_\mathrm{d}$, the solution energy and the diffusion barrier in Ni.}
\label{fig:s-potential}
\end{figure*}

Fig.~\ref{fig:s-potential} sketches the energy of a hydrogen atom across
the membrane at \(773\ \mathrm{K}\), after the surface model of Pick and
Sonnenberg \citep{Pick1985} and Pisarev et al. \citep{Pisarev2008}, for
bare Ni and for the coated membrane, with the places where the rate
constants of the one-layer model (Section 4.2 and Fig.~8 of the main
text) act. The energy is counted from \(\frac{1}{2}\)H\textsubscript{2}
+ Ni. At each Ni face the curve of H\textsubscript{2}, at half the
energy of the molecule, meets the curve of the H atom at the crossing
\(E_\mathrm{c}\).

\textbf{Bare Ni.} H\textsubscript{2} is physisorbed about 3 Å from the
surface, in a well of about 0.03 eV per H\textsubscript{2} (measured on
Cu \citep{LeeK2012}), and dissociates over the crossing. On as-received
Ni the crossing lies 0.2--0.5 eV above \(\frac{1}{2}\)H\textsubscript{2}
\citep{Pick1985, Takagi2011, Bidica2024}. The gas-driven flux through
bare Ni (Section 3.4 of the main text) corresponds to a sticking
probability of about \(10^{-7}\) and, for a sticking prefactor of
0.1--1, to a crossing at 0.45--0.53 eV. The plasma-exposed upstream face
is 6--14 times faster (Section 4.2 of the main text), which corresponds
to a crossing 0.06--0.09 eV lower. Atoms from the plasma arrive 2.24 eV,
half the dissociation energy of H\textsubscript{2}, above
\(\frac{1}{2}\)H\textsubscript{2} and come down the atomic curve into
the chemisorption well at \(-0.50\) eV \citep{Christmann1974} without
passing the crossing; ions arrive with tens of eV and stop a few
nanometres below the surface or are reflected. In the Ni, the subsurface
site lies at \(+0.1\) eV \citep{Ferrin2012}, the solution energy is
\(E_\mathrm{s}=0.13\) eV (Robertson's value, from the database
\citep{Delaporte2023}) and the diffusion barrier \(E_\mathrm{d}=0.42\)
eV \citep{Volkl1978}. The saddles are drawn at 0.55 eV, the permeation
activation energy \citep{Lee2013}. The saddle between the surface and
the first subsurface site was found at about 0.57 eV on a plasma-exposed
polycrystalline foil \citep{Takagi1999} and is computed at 0.23 eV under
Ni(111) and 0.58 eV under Ni(100) \citep{Ferrin2012}. On that
plasma-exposed foil the surface state lay near the level of
\(\frac{1}{2}\)H\textsubscript{2}, not 0.5 eV below it
\citep{Takagi1999}; the well is drawn at the depth measured on clean
single crystals.

\textbf{Coated Ni.} H\textsubscript{2} passes between the grains to the
Ni, or is dissociated at defects and edges of the grains (Section 4.1 of
the main text). Under gas the coated face exchanges H\textsubscript{2}
about ten times faster than as-received Ni (Section 4.2 of the main
text), which corresponds to a crossing about 0.08 eV lower. Atoms and
ions land on the grains. On the basal planes of the h-BN domains a
hydrogen atom is only physisorbed, about 2.2 eV above
\(\frac{1}{2}\)H\textsubscript{2} \citep{Dobrota2026}; the atoms are
held at defects and boron-rich sites: N--H at a B vacancy at \(-2.7\) eV
and H at an N vacancy at \(-1.7\) eV (density-functional calculations
\citep{Dobrota2026}), and B--H and B--H--B bonds, released with
activation energies of 2.2 and 1.1--1.6 eV \citep{Oya2004, Annen1997}.
Most of this hydrogen recombines and leaves as H\textsubscript{2}. The
hydrogen that stays in the grains is atomic and does not pass
\(E_\mathrm{c}\). From the grain surface its path runs through the sites
where the ions stop and along interlayer galleries and grain edges, with
hops of 0.26 eV \citep{Hu2018} under a top at 0.8 eV, the permeation
activation energy through boron and h-BN layers
\citep{Houben2025, Lin2025}. It ends at the B-N-O/Ni interface, from
which the surface-to-subsurface barrier of the Ni leads on. Hydrogen
under h-BN leaves Rh(111) and Pt(111) by about 500 K
\citep{Brugger2010, Wei2016}, so at \(773\ \mathrm{K}\) the interface
holds no hydrogen for long. The energies of the sites in the grains and
at the interface are not known for this film; the figure draws that path
dashed, between these values.

\section{S8. Flux calibration and gas-driven
levels}\label{s8.-flux-calibration-and-gas-driven-levels}

The QMS current at \(m/z=2\) was converted to a hydrogen flux in three
linear steps: the hydrogen flow into the evacuated probe, measured with
an oil-column flowmeter, against the probe pressure on a capacitance
manometer, which gives the effective pumping speed for hydrogen, about
\(31\ \mathrm{L\ s^{-1}}\); a hot-cathode ionization gauge on the probe
against the capacitance manometer at
\(10^{-4}\)--\(10^{-3}\ \mathrm{Torr}\); and the QMS current against the
ionization gauge at \(10^{-7}\)--\(10^{-6}\ \mathrm{Torr}\). The last
step was repeated after each run, because the QMS sensitivity drifts,
and differed by at most 6 \% between the runs; the second, measured with
the bare-Ni run, serves all three.

The gas-driven level of bare Ni in Section 3.4 of the main text is the
one before the reference discharge; before the first discharge it was
\((1.6\)--\(2.0)\times10^{16}\ \mathrm{H\ m^{-2}\ s^{-1}}\), against
which the intact film gives 1.9--2.5. The ratio of the intact film to
bare Ni, 1.4--2.2, is taken with the same zero level for both; with the
zero level after shutoff alone it is 2.0--2.6
(Table~\ref{tab:s-windows}). Through the intact film the flux rose by
\((4.0\)--\(4.1)\times10^{16}\) at gas admission; after the discharge it
dropped by \((7.2\)--\(7.5)\times10^{16}\) at shutoff, rose by
\(7.2\times10^{16}\) within 40 s on readmission, and dropped by about
\(7.5\times10^{16}\) at the final shutoff.

\bibliography{references.bib}